\documentclass[10pt,
twocolumn,
twoside,
superscriptaddress,
nofootinbib,
amsmath,
amssymb,
aps,
prd,
]{revtex4-2}

\usepackage{graphicx}\usepackage{dcolumn}\usepackage{bm}
\usepackage{array}
\usepackage{colortbl}
\usepackage{diagbox}

\usepackage{xcolor}
\usepackage{tikz}
\usepackage{empheq}

\definecolor{lightgray}{gray}{0.95} 
\makeatletter
\def\tagform@#1{(\textcolor{magenta}{#1})}
\makeatother
\usepackage[colorlinks=true,linkcolor=magenta,citecolor=magenta]{hyperref}
\newcommand{\dn}[1]{\textbf{#1}}\hypersetup{urlcolor=magenta}
\makeatletter
\def\FDR@titlekey{title}
\providecommand\bibinfo[2]{#2}
\renewcommand\bibinfo[2]{\def\FDR@tmp{#1}\ifx\FDR@tmp\FDR@titlekey{\itshape\color{teal}#2}\else#2\fi}
\makeatother

\usepackage{nicefrac}

\begin{document}

\title{\color{teal}Functional Dimensional Regularization at Two Loops}

\author{A. Codello}
\email{alessandro.codello@unive.it}
\affiliation{DSMN, Ca' Foscari University of Venice, Via Torino 155, 30172 - Venice, Italy}
\affiliation{IFFI, Facultad de Ingenier\'ia, Universidad de la Rep\'ublica, J.H.y Reissig 565, 11000 Montevideo, Uruguay}

\date{December 2026}

\begin{abstract}
Dimensional regularization subtracts the poles of a single critical dimension. In functional dimensional regularization (FDR) the poles of all critical dimensions are kept at once, which turns the perturbative expansion into a functional renormalization-group flow valid in any dimension. We carry out the first complete two-loop computation in this framework, for a scalar field theory. At two loops the counter-term action becomes a dynamical ingredient: its insertions generate off-diagonal poles, which remove the iterated one-loop running, and the derivative couplings it induces must be fed back into the flow. The resulting beta functionals of the potential and of the wave-function renormalization are finite and $d$-independent, are given by entire threshold functions in closed form, and reproduce the universal two-loop data in three and four dimensions. Combined with the essential scheme, the two-loop flow follows the {\tt Ising} universality class from $d=4$ to $d=2$. In $d=3$ we find $\eta=0.03635$ and $\nu=0.6296$, within $0.14\%$ and $0.07\%$ of the conformal bootstrap, with estimated uncertainties of $4\%$ for $\eta$, dominated by the closure of the flow, and $0.1\%$ for $\nu$; in $d=2$ we find $\eta=0.246$ and $\nu=0.985$.
\end{abstract}

\maketitle

\subsection*{\color{teal}Introduction}\vspace{-0.2cm}

Dimensional regularization (DR) \cite{Bollini:1972ui,Cicuta:1972jf,tHooft:1972tcz,tHooft:1973mfk} is the backbone of perturbative quantum field theory. It preserves gauge and space-time symmetries and is technically simple, which made it the standard tool for the renormalization of gauge theories and for the multi-loop computations behind the precision tests of the Standard Model \cite{tHooft:1972tcz,Weinberg:1995mt}. Combined with the $\varepsilon$-expansion, it is also the standard field-theoretic route to critical phenomena \cite{Wilson:1971dc,Wilson:1973jj,Zinn-Justin:2002ecy}. DR, however, is anchored to a single critical dimension $d_c$: results away from it come from asymptotic series that must be resummed at high order \cite{Zinn-Justin:2002ecy,Pelissetto:2000ek,KompanietsPanzer2017}. Functional renormalization-group (RG) methods overcome this limitation by keeping the full field dependence of the flow, at the price of an explicit regulator and of the associated scheme dependence \cite{Wilson:1973jj,Polchinski:1983gv,Wetterich:1989xg,Wetterich:1992yh,Morris:1993qb,Berges,Dupuis:2020fhh}.

Functional dimensional regularization (FDR) \cite{Beretta:2026zcy,Beretta:2026avu,FDR,FDR2d} combines the technical simplicity of DR with the functional character of the RG flow: instead of subtracting the poles of a single critical dimension, it subtracts those of all critical dimensions at once. Its one-loop beta functionals are the sum of the DR beta functions of all critical dimensions,
\begin{equation}\label{masteroneloop}
\beta^{\mathrm{FDR}}(d) = \sum_{d_c}\mu^{\,d-d_c}\, \beta^{\mathrm{DR}}(d_c)\,,
\end{equation}
including the infrared ones (those for which $d_c>d$). The sum yields exponential threshold functions, without a mass regulator, and a genuine functional flow in continuous dimension. At one loop, in the local potential approximation and at second order in the derivative expansion, FDR reproduces the $\varepsilon$-expansion around the multicritical points and gives critical exponents of the {\tt Ising}, {\tt O(N)} and {\tt Lee-Yang} classes that are competitive with the nonperturbative RG, the conformal bootstrap (CB) and the resummed $\varepsilon$-expansion \cite{Beretta:2026zcy,Beretta:2026avu,FDR,FDR2d,FDRLeeYang}.

Whether FDR is more than a one-loop construction is a nontrivial question. Beyond one loop the subtraction of all critical dimensions produces, besides the familiar double and simple poles at each $d_c$, \emph{off-diagonal} poles: the pole of a diagram at one critical dimension multiplies the parts of the one-loop counter-terms that are finite there. Moreover, the one-loop counter-term is not a finite set of couplings but a functional, which contains every derivative operator. Earlier connections between DR and functional methods \cite{Papenbrock:1994kf,Morris:1999ba,Codello:2013bra,Baldazzi:2020vxk,Baldazzi:2021guw,Kluth:2024lar,Kluth:2026djl} did not address this structure, and a complete two-loop functional generalization of DR has so far been missing.

In this Letter we construct it for a scalar field theory. We derive a two-loop master formula in which the diagonal poles of all critical dimensions give the standard DR beta functions, and the off-diagonal ones, fixed by one-loop data, remove exactly the running generated by iterating the one-loop flow. We compute all poles of the two-loop diagrams, in every even and odd critical dimension, and resum them into the two-loop beta functionals of the potential and of the wave-function renormalization. These are finite and $d$-independent, and are given by four new threshold functions, entire and in closed form. Universality then fixes how the flow must be closed: the LO {\tt Tricritical} and NLO {\tt Ising} data are recovered only once the derivative couplings induced by the counter-term action are fed back, which leads to a consistent closure in the space of the potential $V$ and of the wave-function renormalization $Z$. Finally, in the essential scheme \cite{Baldazzi:2021ydj,Baldazzi:2021orb,FDRessential} we follow the {\tt Ising} class from $d=4$ to $d=2$. In $d=3$ we find $\eta=0.03635$ and $\nu=0.6296$, against the bootstrap values $\eta=0.0363$ and $\nu=0.6300$ \cite{Kos2016,Chang:2024whx}. At the same loop order, the $\varepsilon$-expansion evaluated at $\varepsilon=1$ gives $\eta=\varepsilon^2/54\simeq0.019$ and $\nu\simeq0.645$; our two-loop result is at the level of the six-loop resummed $\varepsilon$-expansion \cite{KompanietsPanzer2017} and of high orders of the derivative expansion \cite{Balog:2019rrg,DePolsi:2020pjk}. Down to $d\simeq2.6$ the agreement with the bootstrap in fractional dimensions is at the per-mille level, and in $d=2$ we find $\eta=0.246$ and $\nu=0.985$. The per-mille agreement of $\eta$ is partly fortunate: the closure of the two-loop flow leaves an ambiguity of about $4\%$ in $\eta$, while $\nu$ is stable to $0.1\%$.

\subsection*{\color{teal}Master formula for the two-loop flow}\vspace{-0.2cm}

The bare action $S_{B}=S+\hbar\Delta S_{1}[S;\mu]+\hbar^{2}\Delta S_{2}[S;\mu]+O(\hbar^3)$ does not depend on $\mu$. The $L$-loop counter-term $\Delta S_L$ is minus the sum, over all critical dimensions $d_c$, of the pole parts in $d$ of the $L$-loop effective action, including the diagrams with insertions of lower-order counter-terms. Write $\beta\equiv\mu\,{\rm d}S/{\rm d}\mu=\hbar\beta_1+\hbar^2\beta_2+\dots$, and let ${\rm D}F[\delta S]\equiv\frac{\rm d}{{\rm d}t}F[S+t\,\delta S]\big|_{t=0}$ be the variation of a functional $F$. Order by order, $\mu\,{\rm d}S_B/{\rm d}\mu=0$ gives
\begin{eqnarray}
\beta_{1} &=&-\mu\partial_{\mu} \Delta S_{1}\,,\nonumber\\
\beta_{2} &=&-\mu\partial_{\mu}\Delta S_{2}-{\rm D} \Delta S_{1}[\beta_{1}]\,,\nonumber\\
\beta_3 &=& \dots
\label{master}
\end{eqnarray}
where $\mu\partial_{\mu}$ acts on the explicit $\mu$. In $\beta_2$ the second term is essential: in FDR $\Delta S_{1}$ is finite for generic $d$, and $-\mu\partial_{\mu}\Delta S_{2}$ alone has poles in $d$.
The counter-terms are sums over all $d_c$ of pole parts in $d$, with coefficients that do not depend on $\mu$ (we write $d_c-d$ rather than $d-d_c$ to save a sign):
\begin{equation}\label{eq:poles1}
\Delta S_1=\sum_{d_c}\mu^{d-d_c}\frac{a{(d_c)}}{d_c-d}
\end{equation}
and
\begin{eqnarray}\label{eq:poles}
\Delta S_2&=&\sum_{d_c}\mu^{2(d-d_c)}\Big[\frac{b_2{(d_c)}}{(d_c-d)^2}
+\frac{b_1{(d_c)}}{d_c-d}\Big]\nonumber\\&&
+\sum_{d_c\neq \delta_c}\mu^{2d-d_c-\delta_c}\frac{c{(d_c,\delta_c)}}{d_c-d}\,.
\end{eqnarray}
The first sum contains the \emph{diagonal} poles: double and simple poles at $d_c$ of monomials that are marginal at $d_c$ itself, which carry $\mu^{2(d-d_c)}$. The last sum contains the \emph{off-diagonal} poles: simple poles at $d_c$ of monomials that are marginal at $\tfrac12(d_c+\delta_c)\neq d_c$, which carry $\mu^{2d-d_c-\delta_c}$. Off-diagonal poles arise only in the diagram with one insertion of the one-loop counter-term: there the pole of the outer loop at $d_c$ multiplies the pieces of $\Delta S_1$ that are finite at $d_c$, i.e.\ those with their pole at $\delta_c\neq d_c$. Since $-\mu\partial_\mu\mu^{d-d_c}=(d_c-d)\mu^{d-d_c}$, the first of \eqref{master} gives
\begin{equation}
\colorbox{lightgray}{$\displaystyle \;\beta_1=\sum_{d_c}\mu^{d-d_c}a{(d_c)}\;$}\label{masterone}
\end{equation}
which is the one-loop master formula \eqref{masteroneloop} of \cite{Beretta:2026zcy,FDR}: the $a(d_c)=\beta_1^{\rm DR}(d_c)$ are the one-loop DR beta functions at $d_c$. Since $\Delta S_1$ is minus the pole part of the one-loop effective action $\Gamma_1$, equivalently
\begin{equation}\label{simplepoles1}
\beta_1=-\sum_{d_c}\Big(\text{simple-pole residue of }\Gamma_1\text{ at }d_c\Big)
\end{equation}
where the residue at each $d_c$ is taken with its $\mu$-dependence, $\mu^{d-d_c}$. Hence
\begin{equation*}
{\rm D}{\Delta S_1}[\beta_1]=\sum_{d_c,\delta_c}\mu^{2d-d_c-\delta_c}\, \frac{{\rm D}{a{(d_c)}}[a{(\delta_c)}]}{d_c-d}\,,
\end{equation*}
while $-\mu\partial_\mu$ multiplies the diagonal terms of $\Delta S_2$ by $2(d_c-d)$ and the off-diagonal ones by $2(d_c-d)+(\delta_c-d_c)$. Finiteness of $\beta_2$ requires the coefficient of each pole to vanish:
\begin{eqnarray}\label{finiteness}
2\,b_2{(d_c)}&=&{\rm D}{a{(d_c)}}[a{(d_c)}]\,,\nonumber\\
(d_c-\delta_c)\,c{(d_c,\delta_c)}&=&-{\rm D}{a{(d_c)}}[a{(\delta_c)}]\,.
\end{eqnarray}
The first relation is the functional form of 't~Hooft's consistency conditions \cite{tHooft:1973mfk}, which at a single $d_c$ fix the higher poles in terms of the simple ones; Eqs.~\eqref{finiteness} generalize them to all critical dimensions at once, and the second relation, which ties together the poles of two different critical dimensions, has no analogue in DR. Both the double poles and the off-diagonal poles are thus fixed by one-loop data, and what remains is twice the simple-pole residues:
\begin{equation}
\colorbox{lightgray}{$\displaystyle \begin{aligned}\beta_2=2\sum_{d_c}\mu^{2(d-d_c)}\,b_1{(d_c)}
+2\!\sum_{d_c \neq \delta_c}\mu^{2d-d_c-\delta_c}\,c{(d_c,\delta_c)}\end{aligned}$}\label{mastertwo}
\end{equation}
We thus conclude that
\begin{equation}\label{simplepoles}
\beta_2=-2\sum_{d_c}\Big(\text{simple-pole residue of }\Gamma_2\text{ at }d_c\Big)
\end{equation}
where $\Gamma_2$ is the two-loop effective action, including the diagram with one insertion of $\Delta S_1$. At each $d_c$ there is a single simple pole, but its residue has a diagonal part, which carries $\mu^{2(d-d_c)}$, and off-diagonal parts, which carry $\mu^{2d-d_c-\delta_c}$. Eq.~\eqref{simplepoles} is the fundamental two-loop FDR master formula for $\beta_2$. A contour-integral form of \eqref{simplepoles1} and \eqref{simplepoles} is derived in the Supplemental Material \cite{FDR2Lbis}. Only the diagonal sum is a sum of two-loop DR beta functions, $\beta_2^{\rm DR}(d_c)=2b_1(d_c)$. The off-diagonal sum, by \eqref{finiteness}, equals $2\sum_{d_c\neq \delta_c}\mu^{2d-d_c-\delta_c}{\rm D}{a(d_c)}[a(\delta_c)]/(\delta_c-d_c)$, which is minus the marginal running that iterating the one-loop flow produces at $d=\tfrac12(d_c+\delta_c)$: the running is not counted twice. This generalizes the functional perturbative renormalization at a single $d_c$ \cite{ODwyer:2007brp,Codello:2017hhh} to all dimensions. In practice, the two-loop flow requires the simple poles, diagonal and off-diagonal, of the two-loop diagrams and of the diagram with one insertion of $\Delta S_1$, in every even and odd critical dimension. We expect this structure to generalize to higher loops \cite{FDR2Lbis}. Eqs.~\eqref{mastertwo}--\eqref{simplepoles} are the first new result of this Letter, in particular their crucial off-diagonal contribution.

\subsection*{\color{teal}The two-loop diagrams in all dimensions}\vspace{-0.2cm}
\tikzset{
 prop/.style={line width=0.6pt},
 vtx/.style={circle,fill=black,inner sep=0pt,minimum size=3.2pt},
}
\newcommand{\eightdiag}{\begin{tikzpicture}[baseline={(0,-0.55ex)},prop]
 \draw (0, 0.24) circle (0.24);
 \draw (0,-0.24) circle (0.24);
 \end{tikzpicture}}
\newcommand{\sundiag}{\begin{tikzpicture}[baseline={(0,-0.55ex)},prop]
 \draw (0,0) circle (0.42);
 \draw (-0.42,0) -- (0.42,0);
 \end{tikzpicture}}
\newcommand{\cbubblediag}{\begin{tikzpicture}[baseline={(0,-0.55ex)},prop]
 \draw (0,0) circle (0.42);
 \node[vtx] at (0,0.42) {};
 \end{tikzpicture}}
\renewcommand{\arraystretch}{1.5}
\begin{table}[t]
\centering\small\setlength{\tabcolsep}{4pt}
\renewcommand{\arraystretch}{1.3}
\begin{tabular}{c|c|c|c|c|c}
$d_c$ & $3$ & $5$ & $7$ & $9$ & $11$\\
\hline
\dn{sun} & $-\frac{\pi}{6\varepsilon}$ & $-\frac{\pi}{12\varepsilon}$ & $-\frac{\pi}{80\varepsilon}$ & $-\frac{\pi}{1120\varepsilon}$ & $-\frac{\pi}{26880\varepsilon}$\\
\dn{cbubble} & $0$ & $0$ & $0$ & $0$ & $0$\\
\hline
$\beta_{2,V}^{\rm DR}|_{(V^{(3)})^2}$ & \cellcolor{green!55!black!45}$\mathbf{\frac{\pi}{3}}$ & \cellcolor{green!55!black!34}$\mathbf{\frac{\pi}{6}}$ & \cellcolor{green!55!black!24}$\mathbf{\frac{\pi}{40}}$ & \cellcolor{green!55!black!15}$\mathbf{\frac{\pi}{560}}$ & \cellcolor{green!55!black!9}$\mathbf{\frac{\pi}{13440}}$\\
\end{tabular}
\caption{Poles of the $(V^{(3)})^{2}$ sector at odd $d_c$, in units $(4\pi)^{-d_c}(V^{(3)})^{2}(V'')^{d_c-3}$. At odd $d_c$ only the \dn{sun} has poles, all simple; the last row is the two-loop DR beta function, colored as the corresponding terms of $F_{\rm odd}$ in \eqref{eq:Foddseries}.}\label{tableodd}
\end{table}
\begin{table*}
\centering\small\setlength{\tabcolsep}{3.5pt}
\begin{tabular}{c|c|c|c|c|c}
$d_c$ & $4$ & $6$ & $8$ & $10$ & $12$\\
\hline
\dn{sun} & $\frac{1}{2\varepsilon^{2}}+\frac{3}{4\varepsilon}$ & $\frac{5}{24\varepsilon^{2}}+\frac{113}{288\varepsilon}$ & $\frac{7}{240\varepsilon^{2}}+\frac{899}{14400\varepsilon}$ & $\frac{83}{40320\varepsilon^{2}}+\frac{162749}{33868800\varepsilon}$ & $\frac{319}{3628800\varepsilon^{2}}+\frac{2001949}{9144576000\varepsilon}$\\
\dn{cbubble} & $-\frac{1}{\varepsilon^{2}}-\frac{1}{2\varepsilon}$ & $-\frac{5}{12\varepsilon^{2}}-\frac{5}{16\varepsilon}$ & $-\frac{7}{120\varepsilon^{2}}-\frac{77}{1440\varepsilon}$ & $-\frac{83}{20160\varepsilon^{2}}-\frac{415}{96768\varepsilon}$ & $-\frac{319}{1814400\varepsilon^{2}}-\frac{43703}{217728000\varepsilon}$\\
total & $-\frac{1}{2\varepsilon^{2}}+\frac{1}{4\varepsilon}$ & $-\frac{5}{24\varepsilon^{2}}+\frac{23}{288\varepsilon}$ & $-\frac{7}{240\varepsilon^{2}}+\frac{43}{4800\varepsilon}$ & $-\frac{83}{40320\varepsilon^{2}}+\frac{5833}{11289600\varepsilon}$ & $-\frac{319}{3628800\varepsilon^{2}}+\frac{166423}{9144576000\varepsilon}$\\
\hline
$\beta_{2,V}^{\rm DR}|_{(V^{(3)})^2}$ & \cellcolor{orange!45}$\mathbf{-\frac12}$ & \cellcolor{orange!34}$\mathbf{-\frac{23}{144}}$ & \cellcolor{orange!24}$\mathbf{-\frac{43}{2400}}$ & \cellcolor{orange!15}$\mathbf{-\frac{5833}{5644800}}$ & \cellcolor{orange!9}$\mathbf{-\frac{166423}{4572288000}}$\\
\end{tabular}
\caption{Diagonal poles of the $(V^{(3)})^{2}$ sector at even $d_c$, with $\varepsilon=d_c-d$, in units $(4\pi)^{-d_c}(V^{(3)})^{2}(V'')^{d_c-3}$; the $\gamma_E$ terms, which cancel, are dropped. The last row is the two-loop DR beta function, colored as the corresponding terms of $F_{\rm even}^{\rm diag}$ in \eqref{eq:EMevendiag}.}\label{table1}
\end{table*}
\begin{table*}
\centering\small\setlength{\tabcolsep}{3.5pt}
\begin{tabular}{c|c|c|c|c|c|c}
$d_c$ & $2$ & $4$ & $6$ & $8$ & $10$ & $12$\\
\hline
\dn{eight} & $\frac{1}{2\varepsilon^{2}}$ & $\frac{1}{2\varepsilon^{2}}+\frac{1}{2\varepsilon}$ & $\frac{1}{8\varepsilon^{2}}+\frac{3}{16\varepsilon}$ & $\frac{1}{72\varepsilon^{2}}+\frac{11}{432\varepsilon}$ & $\frac{1}{1152\varepsilon^{2}}+\frac{25}{13824\varepsilon}$ & $\frac{1}{28800\varepsilon^{2}}+\frac{137}{1728000\varepsilon}$\\
\dn{cbubble} & $-\frac{1}{\varepsilon^{2}}$ & $-\frac{1}{\varepsilon^{2}}-\frac{1}{2\varepsilon}$ & $-\frac{1}{4\varepsilon^{2}}-\frac{3}{16\varepsilon}$ & $-\frac{1}{36\varepsilon^{2}}-\frac{11}{432\varepsilon}$ & $-\frac{1}{576\varepsilon^{2}}-\frac{25}{13824\varepsilon}$ & $-\frac{1}{14400\varepsilon^{2}}-\frac{137}{1728000\varepsilon}$\\
total & $-\frac{1}{2\varepsilon^{2}}$ & $-\frac{1}{2\varepsilon^{2}}$ & $-\frac{1}{8\varepsilon^{2}}$ & $-\frac{1}{72\varepsilon^{2}}$ & $-\frac{1}{1152\varepsilon^{2}}$ & $-\frac{1}{28800\varepsilon^{2}}$\\
\hline
$\beta_{2,V}^{\rm DR}|_{V^{(4)}}$ & $\mathbf{0}$ & $\mathbf{0}$ & $\mathbf{0}$ & $\mathbf{0}$ & $\mathbf{0}$ & $\mathbf{0}$\\
\end{tabular}
\caption{Diagonal poles of the $V^{(4)}$ sector at even $d_c$, in units $(4\pi)^{-d_c}V^{(4)}(V'')^{d_c-2}$. The simple poles cancel at every $d_c$ (last row).}\label{table2}
\end{table*}

\renewcommand{\arraystretch}{1}
We consider the action $S=\int{\rm d}^{d}x\{\tfrac{1}{2}(\partial\phi)^2+V(\phi)\}$ and the loop expansion of the effective action, $\Gamma=S+\hbar\,\Gamma_{1}+\hbar^{2}\,\Gamma_{2}+\dots$, where the two-loop contribution is
\begin{equation}\label{eq:Gamma2}
\Gamma_2=\tfrac18\,\eightdiag\,-\,\tfrac1{12}\,\sundiag\,+\,\tfrac12\,\cbubblediag\,,
\end{equation}
which defines the \dn{eight}, \dn{sun} and \dn{cbubble} diagrams. The last one contains one insertion of the one-loop counter-term which, in FDR, is the full functional $\Delta S_1$ with the poles of all critical dimensions, constructed in the End Matter. Each diagram contributes to the counter-term coefficients $b_2(d_c)$, $b_1(d_c)$ and $c(d_c,\delta_c)$ of \eqref{eq:poles}, which enter the master formula \eqref{mastertwo}; we denote these contributions by a superscript. They are minus the residues of the double and simple poles of the diagram at $d_c$, with $\varepsilon=d_c-d$, and we give them in units $\mu^{2(d-3)}(V^{(3)})^2/(4\pi)^3$ for the $(V^{(3)})^2$ sector and $\mu^{2(d-2)}V^{(4)}/(4\pi)^2$ for the $V^{(4)}$ sector.

We start with the \dn{sun},
\begin{equation*}
-\tfrac{1}{12}\,\sundiag =-\tfrac{1}{12}S_{abc}^{(3)}S_{def}^{(3)}G_{ad}G_{be}G_{cf}\!\to\! -\tfrac{1}{12}(V^{(3)})^2G^3_{ab},
\end{equation*}
where $G_{ab}\equiv(S_{ab}^{(2)})^{-1}\to1/(p^2+V'')$ is the propagator and integration over repeated indices is understood; for a constant field $S^{(3)}_{abc} \to V^{(3)}\,\delta_{ab}\delta_{ac}$ and $S^{(4)}_{abcd} \to V^{(4)}\,\delta_{ab}\delta_{ac}\delta_{ad}$. The equal-mass sunset is a classic Feynman integral \cite{Culumovic:1990,Davydychev:1992mt,Groote:1998ru,Ford:1992pn,Martin:2001vx}; we use
\begin{eqnarray}
-\tfrac{1}{12}\,\sundiag&=&-\tfrac{1}{12}(V^{(3)})^2\,\tfrac{(V'')^{d-3}}{(4\pi)^d}S(d)\,,\nonumber\\
S(d)&=&\Gamma(1-\tfrac{d}{2})\,\Gamma(2-\tfrac{d}{2})\big\{ {}_{2}F_{1}(1,2-\tfrac{d}{2},\tfrac{3}{2},\tfrac{1}{4})
\nonumber\\&&
+\tfrac{1}{d-3}\,{}_{2}F_{1}(1,3-d,\tfrac{5}{2}-\tfrac{d}{2},\tfrac{1}{4})\big\}\,.\label{sunS}
\end{eqnarray}
We write $S(d)=\Gamma(1-\frac d2)\Gamma(2-\frac d2)\,I_{\frac d2}$, with $I_{\frac d2}$ the expression in braces. The \dn{sun} has poles at every critical dimension $d_c\ge3$, all diagonal. At odd $d_c$ they come from $I$ and are simple, since there are no one-loop poles in odd dimensions:
\begin{equation}\label{bodd}
b_1^{\rm sun}(d_c)=\tfrac{\pi}{6}\,\tfrac{(\sqrt{3})^{d_c-3}}{(d_c-2)!}\,X^{d_c-3}\,,\qquad d_c\ {\rm odd}\,,
\end{equation}
with $X\equiv V''/4\pi\mu^2$. At $d_c=3$ this gives the standard two-loop DR beta functional of the {\tt Tricritical} class \cite{ODwyer:2007brp,Codello:2017hhh}, $\beta_{2,V}^{\rm DR}(3)=\tfrac{\pi}{3}\frac{1}{(4\pi)^3}(V^{(3)})^2$ (see Table~\ref{tableodd}). There is no odd-dimensional contribution proportional to $V^{(4)}$: the \dn{eight} and the $V^{(4)}$ part of the \dn{cbubble} have poles only at even $d_c$. At even $d_c$ the product of the two Gamma functions in the \dn{sun}, Eq.~\eqref{sunS}, has a double pole, and with $\gamma_E$ terms dropped
\begin{equation}\label{beven}
b_1^{\rm sun}(d_c)=\tfrac{I'_{\frac{d_c}{2}}-\big(H_{\frac{d_c}{2}-1}+H_{\frac{d_c}{2}-2}\big)I_{\frac{d_c}{2}}}{6\,(\frac{d_c}{2}-1)!\,(\frac{d_c}{2}-2)!}X^{d_c-3}\,,
\end{equation}
\begin{equation}\label{b2sun}
b_2^{\rm sun}(d_c)=-\tfrac{J_{\frac{d_c}{2}-2}}{2\,(\frac{d_c}{2}-1)!\,(\frac{d_c}{2}-2)!}\,X^{d_c-3}\,,
\end{equation}
where $H_k$ are the harmonic numbers and $J_k=\int_0^1{\rm d}\xi\,(1-\xi+\xi^2)^k$, since $I_{\frac{d_c}{2}}=\frac32J_{\frac{d_c}{2}-2}$. For the lowest dimensions the corresponding poles of the diagram are listed in Table~\ref{table1}.

FDR already departs from ordinary perturbation theory by keeping the poles of all even and odd critical dimensions; the \dn{cbubble} is where it departs from it drastically. The one-loop counter-term is a functional and its Hessian is the insertion in
\begin{equation}\label{cbubbledef}
\tfrac12\,\cbubblediag =\tfrac{1}{2}\textrm{Tr}\big[G\Delta S_{1}^{(2)}\big]\,.
\end{equation}
Its $(V^{(3)})^2$ part is
\begin{align}
\tfrac12\,\cbubblediag\,\Big|_{(V^{(3)})^2}&=
\tfrac{1}{4} (V^{(3)})^2\,\tfrac{(V'')^{d-3}}{(4\pi)^d}\,\Gamma(1-\tfrac{d}{2})\,C(d,X)\,,\nonumber\\
C(d,X)&=X^{2-\frac{d}{2}}\sum_{k\ge0}\frac{(-X)^{k}J_{k}}{k!\,(k+2-\tfrac{d}{2})}\,,\label{cbubble}
\end{align}
where $\mu$ enters only through $X$. The diagram has poles at every even $d_c\ge2$ from $\Gamma(1-\tfrac{d}{2})$, and the $k$-th term of the counter-term insertion $C(d,X)$ has a pole at $\delta_c=2k+4$. When $\delta_c=d_c$ they give the diagonal coefficients
\begin{equation}\label{bcbubble}
\begin{split}
b_2^{\rm cbubble}(d_c)\big|_{(V^{(3)})^2}&=\tfrac{J_{\frac{d_c}{2}-2}}{(\frac{d_c}{2}-1)!\,(\frac{d_c}{2}-2)!}\,X^{d_c-3}\,,\\
b_1^{\rm cbubble}(d_c)\big|_{(V^{(3)})^2}&=\tfrac{J_{\frac{d_c}{2}-2}H_{\frac{d_c}{2}-1}}{2\,(\frac{d_c}{2}-1)!\,(\frac{d_c}{2}-2)!}\,X^{d_c-3}\,,
\end{split}
\end{equation}
whose poles are listed in Table~\ref{table1}. In every even dimension $2b_1(d_c)=2\big[b_1^{\rm sun}(d_c)+b_1^{\rm cbubble}(d_c)\big]$ is the two-loop DR beta function of the $(V^{(3)})^2$ sector: at $d_c=4$ and $6$ it gives the well known $\beta_{2,V}^{\rm DR}(4)=-\tfrac{1}{(4\pi)^4}\tfrac{1}{2}V''(V^{(3)})^2$ and $\beta_{2,V}^{\rm DR}(6)=-\tfrac{1}{(4\pi)^6}\tfrac{23}{144}(V'')^3(V^{(3)})^2$ \cite{ODwyer:2007brp,Codello:2017hhh}, while to our knowledge the values at $d_c\ge8$ in Table~\ref{table1} have not been given before. When $\delta_c\neq d_c$, the finite part of $C(d,X)$ multiplies the pole of $\Gamma(1-\tfrac d2)$ and generates the off-diagonal coefficients (Table~\ref{tableoff})
\begin{equation}\label{c-terms}
c(d_c,\delta_c)\big|_{(V^{(3)})^2}=\tfrac{(-1)^{\frac{d_c+\delta_c}{2}}J_{\frac{\delta_c}{2}-2}}{(\frac{d_c}{2}-1)!\,(\frac{\delta_c}{2}-2)!\,(\delta_c-d_c)}\,X^{\frac{d_c+\delta_c}{2}-3}\,,
\end{equation}
with even $d_c\ge2$, $\delta_c\ge4$ and $\delta_c\neq d_c$, in units $\mu^{2(d-3)}(V^{(3)})^2/(4\pi)^3$: these are the coefficients of the off-diagonal poles of \eqref{eq:poles}. Unlike the $V^{(4)}$ part below, $c(d_c,\delta_c)|_{(V^{(3)})^2}$ has no symmetry under $d_c\leftrightarrow\delta_c$: for instance $c(2,4)=-\tfrac12$ while $c(4,2)=0$, since ${\rm D}a(d_c)[a(\delta_c)]|_{(V^{(3)})^2}$ is not symmetric. These off-diagonal poles therefore do not cancel in pairs, and contribute to the two-loop flow of the potential, as we show in the next section. They are the genuinely new two-loop ingredient of FDR; by \eqref{finiteness} they remove the running generated by iterating the one-loop flow. Note that they depend on the potential through $X$: the entry $(d_c,\delta_c)$ of Table~\ref{tableoff} carries $X^{(d_c+\delta_c)/2-3}$, which encodes their $\mu$-dependence $\mu^{2d-d_c-\delta_c}$, different from the $\mu^{2(d-d_c)}$ of the diagonal poles.

Finally, the \dn{eight} diagram
\begin{align*}
\tfrac18\,\eightdiag & =\tfrac{1}{8}S_{abcd}^{(4)}G_{ab}G_{cd} \to \tfrac{1}{8}V^{(4)}G_{aa}^2\\
& = \tfrac{1}{8}V^{(4)}\tfrac{(V'')^{d-2}}{(4\pi)^{d}}\Gamma\big(1-\tfrac{d}{2}\big)^{2}
\end{align*}
is proportional to $V^{(4)}$, as is the part of the \dn{cbubble} with the counter-term tadpole,
\begin{eqnarray}\label{cbubbleV4}
\tfrac12\,\cbubblediag\,\Big|_{V^{(4)}}&=&-\tfrac14V^{(4)}\tfrac{(V'')^{d-2}}{(4\pi)^d}\Gamma\big(1-\tfrac d2\big)\nonumber\\
&&\times X^{1-\frac d2}\sum_{k\ge0}\frac{(-X)^k}{k!\,(k+1-\frac d2)}\,.
\end{eqnarray}
At even $d_c$ their contributions are
\begin{equation}\label{beight}
\begin{split}
b_2^{\rm eight}(d_c)\big|_{V^{(4)}}&=-\tfrac{1}{2\,(\frac{d_c}{2}-1)!^2}\,X^{d_c-2}\,,\\
b_1^{\rm eight}(d_c)\big|_{V^{(4)}}&=-\tfrac{H_{\frac{d_c}{2}-1}}{2\,(\frac{d_c}{2}-1)!^2}\,X^{d_c-2}\,,\\
b_2^{\rm cbubble}(d_c)\big|_{V^{(4)}}&=\tfrac{1}{(\frac{d_c}{2}-1)!^2}\,X^{d_c-2}\,,\\
b_1^{\rm cbubble}(d_c)\big|_{V^{(4)}}&=\tfrac{H_{\frac{d_c}{2}-1}}{2\,(\frac{d_c}{2}-1)!^2}\,X^{d_c-2}\,,
\end{split}
\end{equation}
so the simple-pole coefficients cancel at every $d_c$ (Table~\ref{table2}), as do all the $\gamma_E$ and $\frac1\varepsilon\log V''$ terms. This extends to all even dimensions the well known cancellation of the $V^{(4)}$ terms at $d_c=4$ and $d_c=6$. The \dn{cbubble} also has off-diagonal poles proportional to $V^{(4)}$, since in \eqref{cbubbleV4} the pole of $\Gamma(1-\frac d2)$ at $d_c$ multiplies the $k$-th term of the sum, whose pole is at $\delta_c=2k+2\neq d_c$ (Table~\ref{tableoffV4}): in units $\mu^{2(d-2)}V^{(4)}/(4\pi)^2$,
\begin{equation}\label{cV4}
c(d_c,\delta_c)\big|_{V^{(4)}}=\tfrac{(-1)^{\frac{d_c+\delta_c}{2}+1}}{(\frac{d_c}{2}-1)!\,(\frac{\delta_c}{2}-1)!\,(d_c-\delta_c)}\,X^{\frac{d_c+\delta_c}{2}-2}\,,
\end{equation}
for even $d_c\neq\delta_c$. The \dn{eight} has none, and those of the \dn{cbubble} cancel in pairs, $c(d_c,\delta_c)|_{V^{(4)}}=-c(\delta_c,d_c)|_{V^{(4)}}$, since by \eqref{finiteness} they are fixed by ${\rm D}a(d_c)[a(\delta_c)]|_{V^{(4)}}$, which is symmetric. Hence $\beta_V$ has no $V^{(4)}$ term at two loops. An explicit check of the finiteness relations \eqref{finiteness}, in the $V^{(4)}$ and $(V^{(3)})^2$ sectors, is carried out in the Supplemental Material \cite{FDR2Lbis}.

\begin{table}[t]
\centering\small\setlength{\tabcolsep}{1pt}
\renewcommand{\arraystretch}{1.6}
\begin{tabular}{w{c}{0.95cm}|*{4}{w{c}{1.3cm}|}w{c}{1.3cm}}
\diagbox[width=0.95cm,height=2.4em]{$d_c$}{$\delta_c$} & $2$ & $4$ & $6$ & $8$ & $10$\\
\hline
$2$ & ---& \cellcolor{teal!100!magenta!30}$\tfrac{1}{2\varepsilon}$ & \cellcolor{teal!86!magenta!14}$-\tfrac{5X}{24\varepsilon}$ & \cellcolor{teal!71!magenta!30}$\tfrac{7X^{2}}{120\varepsilon}$ & \cellcolor{teal!57!magenta!14}$-\tfrac{83X^{3}}{6720\varepsilon}$\\
$4$ & \cellcolor{teal!100!magenta!30}$0$ & ---& \cellcolor{teal!71!magenta!30}$\tfrac{5X^{2}}{12\varepsilon}$ & \cellcolor{teal!57!magenta!14}$-\tfrac{7X^{3}}{80\varepsilon}$ & \cellcolor{teal!43!magenta!30}$\tfrac{83X^{4}}{5040\varepsilon}$\\
$6$ & \cellcolor{teal!86!magenta!14}$0$ & \cellcolor{teal!71!magenta!30}$-\tfrac{X^{2}}{4\varepsilon}$ & ---& \cellcolor{teal!43!magenta!30}$\tfrac{7X^{4}}{80\varepsilon}$ & \cellcolor{teal!29!magenta!14}$-\tfrac{83X^{5}}{6720\varepsilon}$\\
$8$ & \cellcolor{teal!71!magenta!30}$0$ & \cellcolor{teal!57!magenta!14}$\tfrac{X^{3}}{24\varepsilon}$ & \cellcolor{teal!43!magenta!30}$-\tfrac{5X^{4}}{72\varepsilon}$ & ---& \cellcolor{teal!14!magenta!30}$\tfrac{83X^{6}}{10080\varepsilon}$\\
$10$ & \cellcolor{teal!57!magenta!14}$0$ & \cellcolor{teal!43!magenta!30}$-\tfrac{X^{4}}{144\varepsilon}$ & \cellcolor{teal!29!magenta!14}$\tfrac{5X^{5}}{576\varepsilon}$ & \cellcolor{teal!14!magenta!30}$-\tfrac{7X^{6}}{960\varepsilon}$ & ---\\
\end{tabular}
\caption{Off-diagonal poles of the \dn{cbubble} in the $(V^{(3)})^2$ sector, in units $\mu^{2(d-3)}(V^{(3)})^{2}/(4\pi)^3$, with $\varepsilon=d_c-d$. Rows: poles of $\Gamma(1-\frac d2)$ at $d_c$; columns: poles of $C(d,X)$ at $\delta_c$ (the column $\delta_c=2$, where $C$ has no pole, completes the anti-diagonals). Each entry is $-c(d_c,\delta_c)/\varepsilon$, with $c$ of \eqref{c-terms}; each anti-diagonal $d_c+\delta_c={\rm const}$, i.e.\ each power of $X$, has its own color. The diagonal (---) is in Table~\ref{table1}.}\label{tableoff}
\end{table}
\begin{table}[t]
\centering\small\setlength{\tabcolsep}{2pt}
\renewcommand{\arraystretch}{1.6}
\begin{tabular}{c|*{4}{w{c}{1.2cm}|}w{c}{1.2cm}}
\diagbox[width=1.1cm,height=2.4em]{$d_c$}{$\delta_c$} & $2$ & $4$ & $6$ & $8$ & $10$\\
\hline
$2$ & ---& \cellcolor{teal!100!magenta!30}$\frac{X}{2\varepsilon}$ & \cellcolor{teal!86!magenta!14}$-\frac{X^{2}}{8\varepsilon}$ & \cellcolor{teal!71!magenta!30}$\frac{X^{3}}{36\varepsilon}$ & \cellcolor{teal!57!magenta!14}$-\frac{X^{4}}{192\varepsilon}$\\
$4$ & \cellcolor{teal!100!magenta!30}$-\frac{X}{2\varepsilon}$ & ---& \cellcolor{teal!71!magenta!30}$\frac{X^{3}}{4\varepsilon}$ & \cellcolor{teal!57!magenta!14}$-\frac{X^{4}}{24\varepsilon}$ & \cellcolor{teal!43!magenta!30}$\frac{X^{5}}{144\varepsilon}$\\
$6$ & \cellcolor{teal!86!magenta!14}$\frac{X^{2}}{8\varepsilon}$ & \cellcolor{teal!71!magenta!30}$-\frac{X^{3}}{4\varepsilon}$ & ---& \cellcolor{teal!43!magenta!30}$\frac{X^{5}}{24\varepsilon}$ & \cellcolor{teal!29!magenta!14}$-\frac{X^{6}}{192\varepsilon}$\\
$8$ & \cellcolor{teal!71!magenta!30}$-\frac{X^{3}}{36\varepsilon}$ & \cellcolor{teal!57!magenta!14}$\frac{X^{4}}{24\varepsilon}$ & \cellcolor{teal!43!magenta!30}$-\frac{X^{5}}{24\varepsilon}$ & --- & \cellcolor{teal!14!magenta!30}$\frac{X^{7}}{288\varepsilon}$\\
$10$ & \cellcolor{teal!57!magenta!14}$\frac{X^{4}}{192\varepsilon}$ & \cellcolor{teal!43!magenta!30}$-\frac{X^{5}}{144\varepsilon}$ & \cellcolor{teal!29!magenta!14}$\frac{X^{6}}{192\varepsilon}$ & \cellcolor{teal!14!magenta!30}$-\frac{X^{7}}{288\varepsilon}$ & ---\\
\end{tabular}
\caption{Off-diagonal poles of the $V^{(4)}$ part of the \dn{cbubble}, Eq.~\eqref{cbubbleV4}, in units $\mu^{2(d-2)}V^{(4)}/(4\pi)^2$; rows, columns and colors as in Table~\ref{tableoff}. Each entry is $-c(d_c,\delta_c)|_{V^{(4)}}/\varepsilon$, with $c$ of \eqref{cV4}, and the entries are antisymmetric. The diagonal (---) is in Table~\ref{table2}.}\label{tableoffV4}
\end{table}
These are the results for the constant-$\phi$ part of the two-loop effective action, which generates $\beta_V$. For $\beta_Z$ we need the diagrams of \eqref{eq:Gamma2} on a slowly varying field or, equivalently, the corresponding two-point diagrams at constant field; their poles in all critical dimensions are derived in the Supplemental Material \cite{FDR2Lbis}.

\subsection*{\color{teal}The two-loop FDR beta functionals}\vspace{-0.2cm}

We expand the $L$-loop beta functionals \eqref{master} in powers of derivatives,
\begin{equation}\label{betaDE}
\beta_{L}=\int {\rm d}^{d}x\, \Bigl\{ \beta_{V}^{(L)} +\beta_Z^{(L)} \tfrac{1}{2}(\partial \phi)^2 + \dots \Bigr\}\,.
\end{equation}
From now on we rescale away the factors of $4\pi$ for simplicity: they are absorbed by $\mu^2\to\mu^2/4\pi$, so that $X=V''/\mu^2$, and by $\hbar\to(4\pi)^{d/2}\hbar$, since each loop carries a factor $(4\pi)^{-d/2}$. The one-loop flow
\begin{equation}\label{oneloopVZ}
\beta_V^{(1)}=\mu^{d}e^{-X}\,,\qquad \beta_Z^{(1)}= -\tfrac{\mu^{d-6}}{6}(V^{(3)})^{2}e^{-X}\,,
\end{equation}
was derived in \cite{Beretta:2026zcy,FDR}. At two loops the $V^{(4)}$ terms cancel (Tables~\ref{table2} and~\ref{tableoffV4}), so we parametrize the two-loop flow of the potential in units of $(V^{(3)})^2$ and expect it to be of the form
\begin{equation}\label{betaV2def}
\beta_V^{(2)}=\mu^{2(d-3)}(V^{(3)})^{2}\,F(X)\,,
\end{equation}
which defines the two-loop threshold function $F$ of the potential. By \eqref{simplepoles} the threshold is simple to obtain: it is $-2$ times the sum, over all critical dimensions, of the simple-pole residues of $\Gamma_2$, which for the $(V^{(3)})^2$ structure are given in Tables~\ref{tableodd}, \ref{table1} and~\ref{tableoff}. We now carry out the sums. At odd $d_c\ge3$ there are only diagonal poles, Eq.~\eqref{bodd}, and their contribution is the sum of the DR beta functions of Table~\ref{tableodd}; this gives the series\footnote{The colors guide the reader from the pole data to the threshold functions.}
\begin{equation}\label{eq:Foddseries}
F_{\rm odd}(X)={\setlength{\fboxsep}{1pt}\colorbox{green!55!black!45}{\makebox[3.35em]{$\displaystyle\vphantom{\tfrac{\pi}{560}X^6}\tfrac{\pi}{3}$}}}{\setlength{\fboxsep}{1pt}\colorbox{green!55!black!34}{\makebox[3.35em]{$\displaystyle\vphantom{\tfrac{\pi}{560}X^6}+\tfrac{\pi}{6}X^2$}}}{\setlength{\fboxsep}{1pt}\colorbox{green!55!black!24}{\makebox[3.35em]{$\displaystyle\vphantom{\tfrac{\pi}{560}X^6}+\tfrac{\pi}{40}X^4$}}}{\setlength{\fboxsep}{1pt}\colorbox{green!55!black!15}{\makebox[3.35em]{$\displaystyle\vphantom{\tfrac{\pi}{560}X^6}+\tfrac{\pi}{560}X^6$}}}+\dots\,,
\end{equation}
with general term $\tfrac\pi3\,3^kX^{2k}/(2k+1)!$, which sums to an elementary function,
\begin{equation}\label{eq:EModd}
F_{\rm odd}(X)=\frac\pi3\,\frac{\sinh\sqrt3X}{\sqrt3X}\,.
\end{equation}
At even $d_c$ the diagonal part is the sum of the two-loop DR beta functions of Table~\ref{table1},
\begin{equation}\label{eq:EMevendiag}
F_{\rm even}^{\rm diag}(X)
={\setlength{\fboxsep}{1pt}\colorbox{orange!45}{$\displaystyle -\tfrac12X$}}{\setlength{\fboxsep}{1pt}\colorbox{orange!34}{$\displaystyle -\tfrac{23}{144}X^3$}}{\setlength{\fboxsep}{1pt}\colorbox{orange!24}{$\displaystyle -\tfrac{43}{2400}X^5$}}{\setlength{\fboxsep}{1pt}\colorbox{orange!15}{$\displaystyle -\tfrac{5833}{5644800}X^7$}}+\dots\,,
\end{equation}
 while the off-diagonal part follows from Table~\ref{tableoff}. By \eqref{simplepoles}, each simple pole in Table~\ref{tableoff} contributes $-2$ times its residue, and the entry at $(d_c,\delta_c)$ carries $X^{(d_c+\delta_c)/2-3}$, so all the entries with the same power of $X$ lie on one anti-diagonal $d_c+\delta_c={\rm const}$, which has its own color in the table. The coefficient of $X^k$ in $F^{\rm off}_{\rm even}$ is thus $-2$ times the sum of the residues on the anti-diagonal $d_c+\delta_c=2k+6$: for instance, the $X^2$ coefficient collects the entries $(d_c,\delta_c)=(2,8)$, $(4,6)$ and $(6,4)$, and gives $-2\big(\tfrac{7}{120}+\tfrac{5}{12}-\tfrac14\big)=-\tfrac{9}{20}$. Summing anti-diagonal by anti-diagonal, with each term in the color of its anti-diagonal,
\begin{equation}\label{eq:offseries}
F_{\rm even}^{\rm off}(X)={\setlength{\fboxsep}{1pt}\colorbox{teal!100!magenta!30}{$\displaystyle\vphantom{\tfrac{\pi}{560}X^6}-1$}}{\setlength{\fboxsep}{1pt}\colorbox{teal!86!magenta!14}{$\displaystyle\vphantom{\tfrac{\pi}{560}X^6}+\tfrac{5}{12}X$}}{\setlength{\fboxsep}{1pt}\colorbox{teal!71!magenta!30}{$\displaystyle\vphantom{\tfrac{\pi}{560}X^6}-\tfrac{9}{20}X^2$}}{\setlength{\fboxsep}{1pt}\colorbox{teal!57!magenta!14}{$\displaystyle\vphantom{\tfrac{\pi}{560}X^6}+\tfrac{391}{3360}X^3$}}+\dots\,,
\end{equation}
 In closed form, by \eqref{mastertwo}, $F^{\rm off}_{\rm even}=2\sum_{d_c\neq\delta_c}c(d_c,\delta_c)|_{(V^{(3)})^2}$, with $c(d_c,\delta_c)|_{(V^{(3)})^2}$ given by \eqref{c-terms}.
The total even part, summing \eqref{eq:EMevendiag} and \eqref{eq:offseries}, is
\begin{equation}\label{eq:Fevenseries}
F_{\rm even}(X)=-1-\tfrac1{12}X-\tfrac9{20}X^2-\tfrac{437}{10080}X^3+\dots\,,
\end{equation}
which has a relatively simple closed form (End Matter):
\begin{widetext}
\begin{equation}\label{eq:EMeven}
F_{\rm even}(X)=\frac{\pi}{6}\frac{5e^{-\sqrt3 X}-e^{\sqrt3 X}}{\sqrt3 X}-\frac{2}{X}\int_0^\infty\!{\rm d}\xi\,\frac{\cosh\xi\,e^{-2X\cosh\xi}}{\cosh3\xi}
-\int_0^1\!{\rm d}\xi\!\int_0^1\!{\rm d}s\,e^{-X\{(1-\xi+\xi^{2})s+\frac1s\}}\,.
\end{equation}
\end{widetext}
The growing exponential of its first term cancels against $F_{\rm odd}$ of \eqref{eq:EModd}, $\frac\pi6\,(e^{\sqrt3X}-e^{-\sqrt3X})/\sqrt3X$, and the total $F=F_{\rm odd}+F_{\rm even}$ decays as $e^{-\sqrt3X}$ at large $X$, as expected for a threshold function. The complete two-loop FDR flow of the potential is
\begin{equation}
\colorbox{lightgray}{$\displaystyle \begin{aligned}\;\beta_{V}=\mu^{d}\,e^{-X}+\mu^{2(d-3)}(V^{(3)})^{2}\,F(X)\end{aligned}$}\label{fullflowV}
\end{equation}
which, as anticipated, has no $V^{(4)}$ term, with the $d$-independent threshold
\begin{eqnarray}
F(X) &=& \big(\tfrac{\pi}{3}-1\big)-\tfrac{1}{12}X+\big(\tfrac{\pi}{6}-\tfrac{9}{20}\big)X^{2}-\tfrac{437}{10080}X^{3}
\nonumber\\&& +\big(\tfrac{\pi}{40}-\tfrac{4489}{75600}\big)X^{4}-\tfrac{1879}{277200}X^5+\dots\label{F}
\end{eqnarray}
whose closed form is the sum of \eqref{eq:EModd} and \eqref{eq:EMeven}. The even part has rational coefficients, so every $\pi$ in $F$ comes from the odd critical dimensions.

For $\beta_Z$ three vertex structures contribute, $(V^{(4)})^2$, $(V^{(3)})^2V^{(4)}$ and $(V^{(3)})^4$ (there is no $V^{(3)}V^{(5)}$ term), and a procedure analogous to the one for the potential, applied to the diagrams of \eqref{eq:Gamma2} in a slowly varying background \cite{Jack:1982hf,FDR2Lbis}, defines one threshold function for each of them and gives the flow of the wave-function renormalization:
\begin{equation}
\setlength{\fboxsep}{1.5pt}\colorbox{lightgray}{$\displaystyle \begin{aligned}\beta_{Z}&=-\tfrac{\mu^{d-6}}{6}(V^{(3)})^{2}e^{-X}+\mu^{2(d-4)}(V^{(4)})^{2}F_{4^2}(X)
\\&\quad
+\mu^{2(d-5)}(V^{(3)})^{2}V^{(4)}F_{3^24}(X)
\\&\quad
+\mu^{2(d-6)}(V^{(3)})^{4}F_{3^4}(X)\end{aligned}$}\label{fullflowZ}
\end{equation}
All three structures must be kept in FDR, even if one is ultimately interested only in the {\tt Ising} class, since the FDR flow is functional and contains all the couplings, not only the marginal ones, so no structure can be discarded by power counting. All two-loop threshold functions are independent of $d$, \emph{entire}, and decay as $e^{-\sqrt3X}$ at large $X$; their closed forms are given in the End Matter, Eqs.~\eqref{eq:EMsurface} and \eqref{eq:EMb0b44}, and their expansions are
\begin{eqnarray}
F_{4^2}(X) & = & -\tfrac{1}{60}+\big(\tfrac{2\pi}{15}-\tfrac{409}{1050}\big)X-\tfrac{391}{15120}X^{2}
\label{Fz}\\&&+\big(\tfrac{11\pi}{315}-\tfrac{15283}{161700}\big)X^{3}-\tfrac{10529}{1572480}X^{4}+\dots \nonumber\\
F_{3^24}(X) & = & \big(\tfrac{746}{1575}-\tfrac{2\pi}{15}\big)-\tfrac{439}{4536}X+\big(\tfrac{\pi}{21}-\tfrac{4661}{72765}\big)X^{2}
\nonumber\\&&-\tfrac{327121}{6486480}X^{3}+\big(\tfrac{157\pi}{11340}-\tfrac{2404867}{113513400}\big)X^{4}+\dots \nonumber\\
F_{3^4}(X) & = & -\tfrac{1343}{45360}+\big(\tfrac{\pi}{35}-\tfrac{54413}{1455300}\big)X-\tfrac{267181}{5765760}X^{2}
\nonumber\\&&+\big(\tfrac{13\pi}{810}-\tfrac{55427}{2402400}\big)X^{3}-\tfrac{71233651}{5881075200}X^{4}+\dots\nonumber
\end{eqnarray}
$F$ and $F_{3^24}$ contain $\pi$ only in even powers of $X$, $F_{4^2}$ and $F_{3^4}$ only in odd powers. The flows \eqref{fullflowV} and \eqref{fullflowZ}, together with these four functions, are the second new result of this Letter.

\subsection*{\color{teal}Higher-derivative operators matter}\vspace{-0.2cm}

The flows \eqref{fullflowV}--\eqref{fullflowZ} are projections of a flow in the full theory space. At one loop the flow is the heat-kernel trace
\begin{equation}\label{beta1Tr}
\beta_1={\rm Tr}\,e^{-S^{(2)}/\mu^2}\,,
\end{equation}
which coincides with a sharp proper-time RG \cite{Bonanno:2000yp,Zappala:2002nx,Litim:2002xm} only in the local potential approximation; beyond it, and at two loops, the FDR flow is not of proper-time form, generates $Z(\phi)$ and all higher-derivative operators, and \eqref{fullflowV}--\eqref{fullflowZ} hold when these are kept and fed back at one loop. We write the action as $S=\int{\rm d}^dx\{V+\tfrac12(1+Z)(\partial\phi)^2\}+S_\partial$, where $Z$ and the couplings with four or more derivatives in $S_\partial$ are generated by the flow; up to order $\partial^{4}$,
\begin{equation}\label{DeltaS}
S_\partial=\int\!\Big\{W_{a}(\Box\phi)^{2}+W_{b}\,\Box\phi\,(\partial\phi)^{2}+W_{c}\,(\partial\phi)^{4}+\dots\Big\}
\end{equation}
In this convention $Z$ is the deviation from the canonical normalization, and $Z=W=0$ for the bare action. Since $Z$ and $W$ are generated at one loop, they are $O(\hbar)$: to order $\hbar^2$ the one-loop terms must be evaluated on the full action, exactly in $Z$ and to first order in $W$, while the two-loop terms can be taken at $Z=W=0$. As in the one-loop FDR flow \cite{Beretta:2026zcy,FDR}, $Z$ feeds back into $\beta_{V}$ and $\beta_{Z}$; to first order in $Z$,
\begin{align}
\Delta\beta_{V\leftarrow Z} & =\mu^{d}\,Z\,Xe^{-X}\,,\nonumber\\
\Delta\beta_{Z\leftarrow Z} & =\Big\{ \mu^{d-6}\big(\tfrac13-\tfrac{X}{6}\big)(V^{(3)})^{2}Z\label{DeltabetaVZ}\\
&\qquad+\mu^{d-4}\big(1+\tfrac{X}{3}\big)V^{(3)}Z'-\mu^{d-2}Z''\Big\} e^{-X}\,.\nonumber
\end{align}
The four-derivative couplings also run at one loop, according to \eqref{beta1Tr} \cite{FDR2Lbis},
\begin{align}
\beta_{W_{a}}= & \tfrac{\mu^{d-8}}{120}(V^{(3)})^{2}e^{-X}\,,\nonumber\\
\beta_{W_{b}}= & \Big\{\tfrac{\mu^{d-8}}{60}V^{(3)}V^{(4)}\!-\!\tfrac{\mu^{d-10}}{180}(V^{(3)})^{3}\Big\}e^{-X}\,,\label{betasW}\\
\beta_{W_{c}}= & \Big\{\tfrac{\mu^{d-8}}{120}(V^{(4)})^{2}\!-\!\tfrac{\mu^{d-10}}{180}(V^{(3)})^{2}V^{(4)}\nonumber\\&\qquad\qquad
\!+\!\tfrac{\mu^{d-12}}{1440}(V^{(3)})^{4}\Big\}e^{-X}\,,\nonumber
\end{align}
and they cannot be dropped, since they feed back into the flows of $V$ and $Z$ \cite{FDR2Lbis}:
\begin{align}\label{DeltabetaVZW}
\Delta\beta_{V\leftarrow W} & =-2\mu^{d+2}\,W_{a}\,X^{2}\,e^{-X}\,,\nonumber\\
\Delta\beta_{Z\leftarrow W} & = \Big\{ \tfrac{1}{3}\mu^{d-4}X(X-4)(V^{(3)})^{2}W_{a}
\nonumber\\&\qquad
-\tfrac{2}{3}\mu^{d-2}(X^{2}+12X-12)V^{(3)}W_{a}'
\\&\qquad
+4\mu^{d-2}(2X-1)V^{(3)}W_{b}
\nonumber\\&\qquad
+8\mu^{d}\big(XW_{a}''-XW_{b}'+(X-1)W_{c}\big)\Big\}\, e^{-X}\,.\nonumber
\end{align}
The same holds for all the couplings with six or more derivatives. Since we are interested in the flow of the couplings of $V$ (and of $Z$), we need to devise a closure of the flow, and there are three ways to do so. Keeping all derivative couplings as independent couplings, each with its own flow as in \eqref{betasW}, i.e.\ working in the full theory space, is impractical. Setting $W=0$, together with all higher-derivative couplings, is instead inconsistent, as we show in the next section. The consistent choice is to eliminate the derivative couplings at the Gaussian fixed point; this is the subject of the next two sections.

\subsection*{\color{teal}Recovering universal data}\vspace{-0.2cm}

The two-loop flow must reproduce the universal data of the {\tt Tricritical} class at leading order (LO) in $d=3$, and those of the {\tt Ising} class at next-to-leading order (NLO) in $d=4$.\footnote{We leave aside the {\tt Lee-Yang} class \cite{FDRLeeYang}, whose marginal coupling is odd, and work with even expansions.} In dimensionless variables we expand the potential and the wave-function renormalization as $v(\varphi)=\sum_n\lambda_{n}\varphi^{n}/n!$ and $z(\varphi)=\sum_n z_{n}\varphi^{n}/n!$, with $n$ even. The dimensionless form of \eqref{fullflowV}--\eqref{fullflowZ} gives
\begin{align}
\beta_{2} & =(\eta-2)\lambda_{2}-\lambda_{4}e^{-\lambda_{2}}+2\lambda_{4}^{2}F(\lambda_{2})\,,\nonumber\\
\beta_{4} & =(d-4+2\eta)\lambda_{4}+(3\lambda_{4}^{2}-\lambda_{6})e^{-\lambda_{2}}\nonumber\\
&\quad+12\lambda_{4}^{3}F'(\lambda_{2})+8\lambda_{4}\lambda_{6}F(\lambda_{2})\,,\nonumber\\
\beta_{6} & =(2d-6+3\eta)\lambda_{6}+(-15\lambda_{4}^{3}+15\lambda_{4}\lambda_{6}-\lambda_{8})e^{-\lambda_{2}}\nonumber\\
&\quad+90\lambda_4^4F''(\lambda_2)+150\lambda_4^2\lambda_6F'(\lambda_2)\nonumber\\
&\quad+(12\lambda_4\lambda_8+20\lambda_{6}^{2})F(\lambda_{2})\,,\nonumber\\
\beta_8 & =\dots
\label{polybetas}
\end{align}
and
\begin{align}
\beta_{z_{2}} & =(d-2+2\eta)z_{2}-\tfrac{1}{3}\lambda_{4}^{2}e^{-\lambda_{2}}+2\lambda_{4}\lambda_{6}F_{4^2}(\lambda_{2})\nonumber\\
&\quad+\lambda_{4}^{3}F_{4^2}'(\lambda_{2})+2\lambda_{4}^{3}F_{3^24}(\lambda_{2})\,,\nonumber\\
\beta_{z_4} & =\dots
\label{polybetasz}
\end{align}
with $\eta=-\lambda_{4}^{2}F_{4^2}(\lambda_{2})$. Note that $F_{3^24}$ cannot be dropped, although only even couplings are kept, and that $F_{3^4}$ enters $\beta_{z_4}$ and the higher $\beta_{z_n}$.

One would expect to recover the LO and NLO beta function of the marginal coupling by setting all the other couplings to zero. For the {\tt Ising} class at $d=4$ this gives
\begin{align}
\beta_4\big|_{\lambda_{i\neq4}=0}&=3\lambda_{4}^{2}+\big\{{-2F_{4^2}(0)}+12F'(0)\big\}\lambda_{4}^{3}\nonumber\\
&=3\lambda_{4}^{2}-\tfrac{29}{30}\lambda_{4}^{3}\,,
\end{align}
with $\eta=\tfrac1{60}\lambda_4^2$, instead of $3\lambda_4^2-\tfrac{17}{3}\lambda_{4}^{3}$ and $\eta=\tfrac16\lambda_4^2$. For the {\tt Tricritical} class at $d=3$ it gives $\beta_6|_{\lambda_{i\neq6}=0}=20F(0)\lambda_6^2=20(\tfrac\pi3-1)\lambda_{6}^{2}$, instead of $\tfrac{20\pi}{3}\lambda_6^2$. The puzzle is sharpened by the result shown in \cite{Beretta:2026zcy}: the one-loop flow of $V$ and $Z$ analysed there\footnote{This result was obtained with the \emph{light} flow, in which $Z$ did not feed back into the flow of the potential, i.e.\ it was assumed that $\Delta\beta_{V\leftarrow Z}=0$.}, summed over all $d_c$, already reproduces the two-loop $\beta_{\lambda}$, $\eta$ and the whole RG spectrum to order $\varepsilon^2$ in $d=4-\varepsilon$, so that adding the two-loop terms seems to overcount.

The resolution is that the perturbative beta function is the marginal beta function in which all other couplings have been eliminated at the Gaussian fixed point,
\begin{equation}
\mathcal B_n(\lambda_n)\equiv\beta_n\big(\lambda_n,\lambda^*_{i\neq n}(\lambda_n)\big)\,,
\end{equation}
where the $\lambda^*_{i}(\lambda_n)$ solve $\beta_i=0$ order by order in the marginal coupling $\lambda_n$, as in the functional RG \cite{Papenbrock:1994kf,Codello:2013bra,Zappala:2002nx,Morris:1998da}. All couplings must be included in this step, and in FDR these are not only those of the potential: the counter-term action contains every derivative operator, whose one-loop flow feeds back into the potential.

{\tt Tricritical}.
The flow of the potential alone suffices in $d=3$. At the Gaussian fixed point and to leading order, $\beta_4=0$ in \eqref{polybetas} gives $\lambda_{4}^{*}=-\lambda_{6}$ and $\beta_8=0$ gives $\lambda_{8}^{*}=-35\lambda_{6}^{2}$, while $\lambda_2^*$ and $\eta$ are of higher order, so
\begin{align}
\mathcal{B}_{6} & = 20F(0)\lambda_6^2+15\lambda_{4}^{*}\lambda_6-\lambda_{8}^{*}\nonumber\\
& =\big\{20\big(\tfrac{\pi}{3}-1\big)-15+35\big\}\lambda_{6}^{2}=\tfrac{20\pi}{3}\lambda_{6}^{2}\,,
\end{align}
the DR value, given by the pole at $d_c=3$ of the \dn{sun} diagram.

{\tt Ising}.
Here we must add both the contributions of $Z$, Eq.~\eqref{DeltabetaVZ}, and of $W_c$ in \eqref{betasW}, whose dimensionless form we expand as $w_c(\varphi)=\sum_n c_n\varphi^n/n!$. To first order, $z$ feeds back as
\begin{equation}
\Delta\beta_{4\leftarrow z}=6\lambda_{4} z_{2}\,e^{-\lambda_{2}}+\dots,\qquad\Delta\eta=z_{2}\,e^{-\lambda_{2}}\,,
\end{equation}
while $w_c$, generated at one loop, flows according to \eqref{betasW},
\begin{equation}\label{betac0}
\beta_{c_{0}}=(d+2\eta)c_{0}+\tfrac{1}{120}\lambda_{4}^{2}\,e^{-\lambda_{2}}\,,
\end{equation}
and feeds back into $\eta$ only:
\begin{equation}
\eta=-\lambda_{4}^{2}\,F_{4^2}(\lambda_{2})+z_{2}\,e^{-\lambda_{2}}+8(1-\lambda_{2})\,c_{0}\,e^{-\lambda_{2}}\,.
\end{equation}
The Gaussian values to leading order, $\lambda_{2}^{*}=-\tfrac{1}{2}\lambda_{4}$, $\lambda_{6}^{*}=\tfrac{15}{2}\lambda_{4}^{3}$, $z_{2}^{*}=\tfrac{1}{6}\lambda_{4}^{2}$ and $8c_{0}^{*}=-\tfrac{1}{60}\lambda_{4}^{2}$, obtained from $\beta_2=0$ and $\beta_6=0$ in \eqref{polybetas}, $\beta_{z_2}=0$ in \eqref{polybetasz} and $\beta_{c_0}=0$ in \eqref{betac0}, give $\eta=\big(\tfrac1{60}+\tfrac16-\tfrac1{60}\big)\lambda_4^2=\tfrac16\lambda_{4}^{2}$ and
\begin{align*}
\mathcal B_4&=3\lambda_{4}^{2}-3\lambda_{2}^*\lambda_{4}^{2}+2\eta\lambda_{4}+12F'(0)\lambda_{4}^{3}-\lambda_{6}^*+6\lambda_{4}z_{2}^*
\nonumber\\&
=3\lambda_{4}^{2}+\big(\tfrac{3}{2}+\tfrac{1}{3}-1-\tfrac{15}{2}+1\big)\lambda_{4}^{3}
=3\lambda_{4}^{2}-\tfrac{17}{3}\lambda_{4}^{3}\,,
\end{align*}
which finally are the correct universal NLO results.

The comparison with the one-loop flow of \cite{Beretta:2026zcy} is instructive. There, neither the two-loop term $12F'(0)\lambda_4^3=-\lambda_4^3$ nor the feedback $6\lambda_4z_2^*=+\lambda_4^3$ of $Z$ on the potential was present, and they cancel each other. For $\eta$, neither the two-loop $-F_{4^2}(0)\lambda_4^2=+\tfrac1{60}\lambda_4^2$ nor the feedback $8c_0^*=-\tfrac1{60}\lambda_4^2$ of the induced $W_c$ was present, and again they cancel. The result of \cite{Beretta:2026zcy}, that the one-loop FDR flow summed over all $d_c$ reproduces the two-loop results at $d_c=4$, is a consequence of this double cancellation, and there is no overcounting. We thus learn that universality, and hence $\varepsilon$-correctness, requires the consistent inclusion of the higher-derivative couplings generated by the one-loop flow \eqref{beta1Tr} and which are present in the counter-term action.

\subsection*{\color{teal}Consistent closure of the flow}\vspace{-0.2cm}

We now extend the elimination of the previous section to all derivative operators. The one-loop flow acts on the full theory space $(V,Z,W,H,K,\dots)$, where $W$, $H$, $K,\dots$ collect the couplings with $4,6,8,\dots$ derivatives. We keep $(V,Z)$ and eliminate the rest.

Consider first the simplest four-derivative coupling, $W_a$. To leading order its Gaussian value is minus its counter-term. Since $\beta_{W_a}=-\mu\partial_\mu\Delta S_1|_{W_a}$ has its pole at $d_c=8$,
\begin{equation}\label{Wagauss}
W_{a}=-\Delta S_{1}|_{W_{a}}=\tfrac{\mu^{d-8}}{d-8}\,\tfrac{1}{120}(V^{(3)})^{2}+O(X)\,.
\end{equation}
Then, from \eqref{DeltabetaVZW},
\begin{equation}\label{DbVWgauss}
\Delta\beta_{V\leftarrow W}=-2\mu^{d+2}W_{a}X^{2}+\dots\!=\!-\tfrac{\mu^{2(d-3)}}{60(d-8)}(V^{(3)})^{2}X^{2}+\dots
\end{equation}
which modifies $\beta_V^{(2)}$ in \eqref{fullflowV} as
\begin{equation}\label{betaV2mod}
\beta_V^{(2)}\to\mu^{2(d-3)}(V^{(3)})^{2}\Big\{ F(X)-\tfrac{1}{60(d-8)}X^{2}+\dots\Big\} ,
\end{equation}
so we define the closed threshold
\begin{align}
\mathcal{F}^{d}(X) & \equiv F(X)-\tfrac{1}{60(d-8)}X^{2} +\dots\label{calFexample}\\
& =\big(\tfrac{\pi}{3}-1\big)-\tfrac{1}{12}X+\big(\tfrac{\pi}{6}-\tfrac{9}{20}-\tfrac{1}{60(d-8)}\big)X^{2}
+\dots\nonumber
\end{align}
The pole signals that at $d_c=8$, where $W_a$ is marginal, $W_a$ must be kept as an independent coupling; below $d=8$ it is a finite, $d$-dependent correction, which does not affect the marginal coefficients at $d=3$ and $d=4$, since it starts at $X^2$.

The same steps apply to all eliminated couplings at once. At the Gaussian fixed point, and to leading order, the eliminated part of the action is minus the corresponding part of the counter-term action, $S_\partial=-\hbar\,\Delta S_1|_{\partial}$, where $|_\partial$ denotes the terms with four or more derivatives, as in \eqref{DeltaS}. At constant field $\beta_V$ needs only the Hessian of $S_\partial$, i.e.\ minus the part of order $q^4$ and higher of the counter-term Hessian, Eq.~\eqref{Kpartial} of the End Matter. Inserted in the one-loop flow \eqref{beta1Tr}, it gives $\Delta\beta_V=-\mu^{d-2}\,e^{-X}S_\partial^{(2)}(-V'')$. The result is the full expression for the closed threshold of the potential,
\begin{equation}\label{calF}
\mathcal F^{d}(X)=F(X)+\tfrac12e^{-X}\,{\textstyle\sum_{k\ge2}}\tfrac{(-X)^{k}\,(J_{k}-1+\frac{k}{6})}{k!\,(k+2-\frac d2)}\,.
\end{equation}
The $k$-th term is the feedback of the couplings $\propto (V^{(3)})^2\partial^{2k}$, with its pole at $d_c=2k+4$ where they are marginal: $d_c=8$ for $W$, $d_c=10$ for $H$, and so on.

For $\beta_Z$ the same procedure also requires the three- and four-point vertices of $S_\partial$ \cite{FDR2Lbis}, and leads to the closed thresholds $\mathcal F^d_{4^2}$, $\mathcal F^d_{3^24}$ and $\mathcal F^d_{3^4}$, which show the same structure, simple poles at $d_c=8,10,\dots$ with rational residues added to the $d$-independent thresholds:
\begin{widetext}
\begin{align}
\mathcal{F}_{4^2}^{d}(X) & =-\tfrac{1}{60}-\tfrac{1}{15(d-8)}
+\big(\tfrac{2\pi}{15}-\tfrac{409}{1050}+\tfrac{2}{15(d-8)}+\tfrac{11}{210(d-10)}\big)X
-\big(\tfrac{391}{15120}+\tfrac{1}{10(d-8)}+\tfrac{47}{420(d-10)}+\tfrac{13}{630(d-12)}\big)X^{2}+\dots\nonumber\\
\mathcal{F}_{3^{2}4}^{d}(X) & =\tfrac{746}{1575}-\tfrac{2\pi}{15}+\tfrac{1}{15(d-8)}+\tfrac{11}{315(d-10)}
-\big(\tfrac{439}{4536}+\tfrac{1}{15(d-8)}+\tfrac{25}{126(d-10)}+\tfrac{26}{945(d-12)}\big)X\nonumber\\
&\qquad+\big(\tfrac{\pi}{21}-\tfrac{4661}{72765}+\tfrac{1}{45(d-8)}+\tfrac{19}{105(d-10)}+\tfrac{4}{27(d-12)}+\tfrac{113}{10395(d-14)}\big)X^{2}+\dots\nonumber\\
\mathcal{F}_{3^{4}}^{d}(X) & =-\tfrac{1343}{45360}-\tfrac{53}{1260(d-10)}-\tfrac{13}{3780(d-12)}
+\big(\tfrac{\pi}{35}-\tfrac{54413}{1455300}-\tfrac{1}{90(d-8)}+\tfrac{9}{140(d-10)}+\tfrac{41}{630(d-12)}+\tfrac{113}{41580(d-14)}\big)X\nonumber\\
& \qquad-\big(\tfrac{267181}{5765760}-\tfrac{1}{72(d-8)}+\tfrac{1}{36(d-10)}+\tfrac{79}{945(d-12)}+\tfrac{41}{990(d-14)}+\tfrac{2329}{2162160(d-16)}\big)X^{2}+\dots
\label{Bdseries}
\end{align}
\end{widetext}
The $d$-dependence enters only through the eliminated couplings, fixed at their Gaussian value, i.e.\ minus their counter-term, whose power of $\mu$ and pole are those of the dimension where they are marginal; closed integral representations are given in the End Matter. At each critical dimension $d_c<8$ the pole terms reproduce the effect of eliminating these couplings at the Gaussian fixed point, so that the universal two-loop data are preserved. The closed thresholds thus close the two-loop FDR flow consistently in the subspace of $V$ and $Z$. The closure procedure, and the closed two-loop FDR flow implied by \eqref{calF} and \eqref{Bdseries}, are the third new result of this Letter.

\begin{figure*}
\centering
\includegraphics[width=1\textwidth]{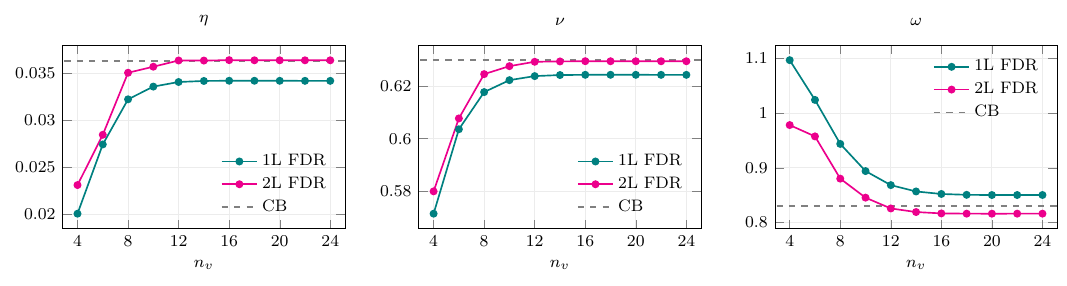}
\caption{Convergence of the one- and two-loop essential FDR critical exponents of the {\tt Ising} class in $d=3$ with the order $n_v$ of the polynomial truncation $\varphi^{n_v}$, compared to the CB. From one to two loops the error goes from $-5.9\%$ to $+0.14\%$ for $\eta$ and from $-0.9\%$ to $-0.07\%$ for $\nu$, while $\omega$ moves from $+2.5\%$ to $-1.7\%$.}
\label{convergence3d}
\end{figure*}

\subsection*{\color{teal}Essential FDR flow at two loops}\vspace{-0.2cm}

To study the Wilson--Fisher fixed point, describing the {\tt Ising} universality class, we use essential FDR \cite{FDRessential}, i.e.\ FDR in the essential scheme \cite{Baldazzi:2021ydj,Baldazzi:2021orb}, in which only the couplings that are not redundant are kept. A field redefinition $\phi\to\phi+\varepsilon\,\Psi(\phi)$ changes the bare action only by terms proportional to its equations of motion; it adds $-\Psi V'$ to the flow of $V$ and $-2\Psi'$ to that of $Z$ at $Z=0$. Choosing $2\Psi'=\beta_Z$ keeps the field normalization fixed along the flow; since $\beta_Z$ includes its two-loop part, the generator is fixed order by order in $\hbar$, and the frame is defined consistently at two loops, with no separate loop correction to the field redefinition, so that $\Delta\beta_{V\leftarrow Z}$ and $\Delta\beta_{Z\leftarrow Z}$ drop out and the flow lives in the space $(V,0)$. In terms of the dimensionless potential $v(\varphi)$ and generator $f(\varphi)$, the one-loop essential FDR flow \cite{FDRessential} then generalizes to
\begin{equation}
\colorbox{lightgray}{$\displaystyle \begin{aligned}
\beta_{v} & = -d\,v+\big(\tfrac{d-2}{2}\varphi-f\big)v'+e^{-v''}\!+\mathcal{F}^{d}(v'')\,(v''')^{2}\\
2f' & = -\tfrac{1}{6}(v''')^{2}\,e^{-v''}\!+\mathcal{F}_{4^2}^{d}(v'')\,(v'''')^{2}\\
&\qquad+\mathcal{F}_{3^{2}4}^{d}(v'')\,(v''')^{2}v''''+\mathcal{F}_{3^{4}}^{d}(v'')\,(v''')^{4}
\end{aligned}$}\label{essflow}
\end{equation}
with $f(0)=0$. The anomalous dimension is read from the leading $\mathbb{Z}_{2}$-odd eigenvalue, $\theta_1=-\tfrac{d+2-\eta}{2}$, and $\nu$ and $\omega$ from the even ones (see below); at $d=4$ the one-loop flow already gives $\eta=\lambda_{4}^{2}/6$. Through $f$ the field redefinition restores the effect of $Z$ on the propagator, so that at one loop \eqref{essflow} is equivalent to the full FDR flow at order $\partial^2$ of \cite{FDR}.

\nocite{LeGuillouZinnJustin1987,El-Showk:2013nia,CappelliMaffiOkuda2019,KompanietsWiese2020,Henriksson:2022gpa,Bonanno:2022ztf}

We expand around $\varphi=0$ in all powers, without assuming $\mathbb{Z}_{2}$ symmetry: $v(\varphi)=\sum_{n\ge1}\lambda_{n}\frac{\varphi^{n}}{n!}$ and $f(\varphi)=\sum_{n\ge1}\gamma_{n}\frac{\varphi^{n}}{n!}$. Defining $\beta_{n}=\partial_{\varphi}^{n}\beta_v|_{0}$ and $\gamma_{n}=\partial_{\varphi}^{n-1}f'|_{0}$, Eq.~(\ref{essflow}) gives, with $\hbar$ marking the two-loop terms,
\begin{align}
\beta_{1} & =-\big(\tfrac{d}{2}+1+\gamma_{1}\big)\lambda_{1}-\lambda_{3}e^{-\lambda_{2}}+\hbar\big\{2\lambda_{3}\lambda_{4}\mathcal F+\lambda_{3}^{3}\mathcal F'\big\}\nonumber\\
\beta_{2} & =-2(1+\gamma_{1})\lambda_{2}-\gamma_{2}\lambda_{1}+(\lambda_{3}^{2}-\lambda_{4})e^{-\lambda_{2}}\nonumber\\
&\quad+\hbar\big\{2(\lambda_{4}^{2}+\lambda_{3}\lambda_{5})\mathcal F+5\lambda_{3}^{2}\lambda_{4}\mathcal F'+\lambda_{3}^{4}\mathcal F''\big\}\nonumber\\
\beta_{3} & =\dots\label{betan}
\end{align}
and
\begin{align}
\gamma_{1} & =-\tfrac{1}{12}\lambda_{3}^{2}e^{-\lambda_{2}}+\tfrac{\hbar}{2}\big\{\lambda_{4}^{2}\mathcal F_{4^{2}}+\lambda_{3}^{2}\lambda_{4}\mathcal F_{3^{2}4}+\lambda_{3}^{4}\mathcal F_{3^{4}}\big\}\nonumber\\
\gamma_{2} & =\tfrac{1}{12}\big(\lambda_{3}^{3}-2\lambda_{3}\lambda_{4}\big)e^{-\lambda_{2}}+\hbar\big\{\lambda_{4}\lambda_{5}\mathcal F_{4^{2}}+2\lambda_{3}^{3}\lambda_{4}\mathcal F_{3^{4}}\nonumber\\
&\quad+\tfrac{1}{2}(\lambda_{3}^{2}\lambda_{5}+2\lambda_{3}\lambda_{4}^{2})\mathcal F_{3^{2}4}+\lambda_{3}\lambda_{4}^{2}\mathcal F'_{4^{2}}\nonumber\\
&\quad+\lambda_{3}^{3}\lambda_{4}\mathcal F'_{3^{2}4}+\lambda_{3}^{5}\mathcal F'_{3^{4}}\big\}\nonumber\\
\gamma_{3} & =\dots\label{gamman}
\end{align}
where $\mathcal F\equiv\mathcal F^d$, $\mathcal F_i\equiv\mathcal F^d_i$ ($i=4^2,3^24,3^4$), all evaluated at $\lambda_2$. At $\hbar=0$ these are the one-loop $\beta_{n}$ and conditions of \cite{FDRessential}. The two-loop part of $\beta_{n}$ comes only from $\mathcal F^d$, while $\mathcal F^d_{4^2}$, $\mathcal F^d_{3^24}$ and $\mathcal F^d_{3^4}$ enter only through the $\gamma_{n}$.

We first use (\ref{gamman}) to eliminate the $\gamma_n$ from (\ref{betan}), so that the $\beta_n$ depend on the couplings $\lambda_n$ alone. We then truncate the theory space, keeping $\lambda_1,\dots,\lambda_{n_v}$ and setting $\lambda_{n>n_v}=0$, i.e.\ the polynomial truncation $\varphi^{n_v}$; truncation is needed because the flow is not closed: at one loop $\beta_n$ depends on $\lambda_{n+2}$, and at two loops also on $\lambda_{n+3}$, both directly through $\mathcal F^d$ and through the $\gamma_n$. For each $n_v$ we solve for the $\mathbb{Z}_2$-even fixed point ($\lambda_{\rm odd}=0$), starting from the solution at the previous $n_v$. The critical exponents follow from the stability matrix $M_{nm}=\partial\beta_n/\partial\lambda_m|_*$, which at a $\mathbb{Z}_2$-even fixed point is block diagonal in parity. Then, with $\theta_1$ the lowest odd eigenvalue and $\theta_2,\theta_4$ the two lowest even ones, $\eta=d+2+2\theta_1$, $\nu=-1/\theta_2$ and $\omega=\theta_4$.

The two-loop terms are included at first order in $\hbar$, which is exactly the accuracy of a two-loop flow. We write the fixed point as $\lambda_*=\lambda_*^{(1)}+\hbar\,\delta\lambda$, around the one-loop solution $\lambda_*^{(1)}$, and compute the shifts
\begin{equation*}
 \delta\lambda=-M_1^{-1}\beta^{(2)}(\lambda_*^{(1)})\,,\qquad
 \delta M=\partial\beta^{(2)}+(\partial M_1)\cdot\delta\lambda\,,
\end{equation*}
where $M_1$ is the one-loop stability matrix. The shift of the eigenvalues, $\delta\theta_i=\ell_i\,\delta M\,r_i/\ell_ir_i$, where $\ell_i$ and $r_i$ are the left and right eigenvectors of $M_1$, is ordinary first-order perturbation theory for a non-symmetric matrix.

\begin{figure*}
\centering
\includegraphics[width=1\textwidth]{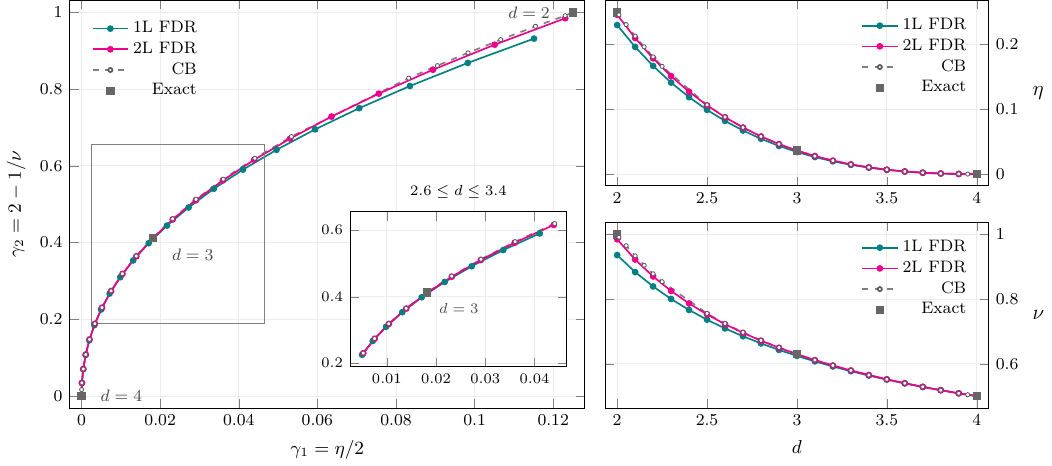}
\caption{(Left) The {\tt Ising} fixed point in the $(\gamma_1,\gamma_2)=(\tfrac\eta2,2-\tfrac1\nu)$ plane for $2\leq d \leq 4$, in steps of $0.1$ in $d$, compared to the CB in fractional dimensions \cite{CappelliMaffiOkuda2019,Henriksson:2022gpa,Bonanno:2022ztf} and to the exact values at $d=2$ and $d=4$ (together with the CB point at $d=3$). Inset: zoom on $2.6\le d\le3.4$. (Right) Critical exponents $\eta$ and $\nu$ for $2\leq d \leq 4$: two-loop essential FDR compared to one-loop and to the CB.}
\label{gamma12}
\end{figure*}
In three dimensions the one-loop essential flow gives $\eta = 0.03416$, $\nu = 0.62436$ and $\omega = 0.8503$, also confirmed by solving the flow in function space \cite{FDRessential}. These values are very close to those of the standard FDR flow at order $\partial^2$ of \cite{FDR}. The corresponding two-loop comparison requires the full two-loop flow at order $\partial^2$ outside the essential scheme, and will be given in \cite{FDR2Lbis}. At two loops (Fig.~\ref{convergence3d}) we find
\begin{equation}
\eta=0.03635\,,\qquad \nu=0.62955\,,\qquad\omega=0.816\,.
\end{equation}
The anomalous dimension and the correlation-length exponent move onto the bootstrap values, $\eta=0.036298$ and $\nu=0.629971$ \cite{Chang:2024whx}, with relative errors of $+0.14\%$ and $-0.07\%$, while $\omega$ overshoots by about as much as the one-loop value was too large; settling $\omega$ requires the three-loop terms. Keeping the two-loop terms to second order in $\hbar$ shifts $(\eta,\nu,\omega)$ by $(+0.0002,+0.0007,-0.002)$. Letting the eliminated couplings that feed back into $V$ and $Z$ run with their one-loop flow, instead of fixing them at their Gaussian values, gives the same $\nu$ and $\omega$ within $10^{-4}$ and $10^{-3}$, but $\eta=0.0349$, $4\%$ lower; the scheme dependence is only $0.4\%$ \cite{FDR2Lbis}. Dropping the feedback of the eliminated couplings, i.e.\ using $F$ and $F_i$ instead of $\mathcal F^d$ and $\mathcal F^d_i$, would give $\eta=0.0388$, but this is the inconsistent closure, which misses the universal data. We therefore quote $\eta=0.0364(15)$, $\nu=0.6296(7)$ and $\omega=0.816(5)$, where the error of $\eta$ is the closure ambiguity and those of $\nu$ and $\omega$ come from the second-order terms \cite{FDR2Lbis}. The bootstrap $\eta$ and $\nu$ lie inside these bands, $\omega$ does not.

\begin{table*}[t]
\begin{minipage}[c]{0.615\textwidth}
\centering\small\setlength{\tabcolsep}{1.5pt}
\renewcommand{\arraystretch}{2.0}
\begin{tabular}{ll|ccccccccccc}
 & $d$ & $4$ & $3.8$ & $3.5$ & $3.2$ & $3.0$ & $2.8$ & $2.6$ & $2.5$ & $2.2$ & $2.1$ & $2.0$\\
\hline
 & 1L & $0$ & $.00086$ & $.006517$ & $.0197$ & $.0342$ & $.0545$ & $.0821$ & $.0992$ & $.167$ & $.197$ & $.230$\\
$\eta$ & 2L & $0$ & $.00088$ & $.006810$ & $.0208$ & $.0363$ & $.0582$ & $.0878$ & $.1062$ & $.179$ & $.210$ & $.246$\\
 & CB & $0$ & $.00088$ & $.006788$ & $.0208$ & $.0363$ & $.0582$ & $.0882$ & $.1068$ & $.181$ & $.213$ & $.25$\\
\hline
 & 1L & $.5$ & $.5181$ & $.55097$ & $.5917$ & $.6244$ & $.6629$ & $.7092$ & $.7362$ & $.8388$ & $.8835$ & $.936$\\
$\nu$ & 2L & $.5$ & $.5183$ & $.55204$ & $.5947$ & $.6295$ & $.6713$ & $.7223$ & $.7524$ & $.8698$ & $.9221$ & $.985$\\
 & CB & $.5$ & $.5183$ & $.55206$ & $.5948$ & $.6300$ & $.6723$ & $.7244$ & $.7554$ & $.8780$ & $.9334$ & $1$\\
\hline
 & 1L & $0$ & $.186$ & $.4384$ & $.684$ & $.850$ & $1.022$ & $1.200$ & $1.293$ & $1.586$ & $1.688$ & $1.792$\\
$\omega$ & 2L & $0$ & $.183$ & $.4261$ & $.659$ & $.816$ & $.977$ & $1.144$ & $1.231$ & $1.503$ & $1.596$ & $1.688$\\
 & CB & $0$ & $.183$ & $.4282$ & $.666$ & $.830$ & $1.003$ & $1.193$ & $1.297$ & $1.664$ & $1.822$ & $2$\\
\end{tabular}\par\vspace*{0.85cm}\mbox{}
\end{minipage}\hfill
\begin{minipage}[c]{0.37\textwidth}
\centering
\includegraphics[width=\textwidth]{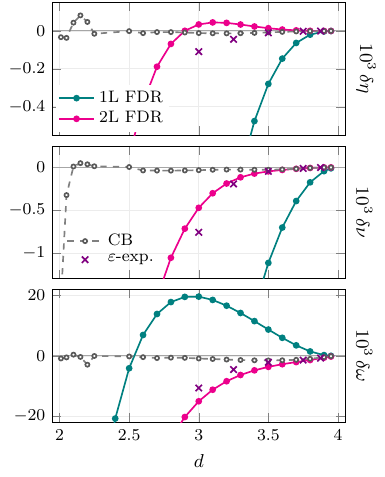}
\end{minipage}
\caption{{\tt Ising} exponents from $d=4$ to $d=2$. (Left) One- (1L) and two-loop (2L) essential FDR against the bootstrap in fractional dimensions (CB), from \cite{Henriksson:2022gpa} for $d\ge2.6$ (raw data) and from \cite{CappelliMaffiOkuda2019,Bonanno:2022ztf} for $d\le2.5$ (Table 1 of \cite{Bonanno:2022ztf}), and the exact values at $d=4$ and $d=2$. (Right) Deviations from the bootstrap fit of \cite{Bonanno:2022ztf}, in units of $10^{-3}$: one- and two-loop essential FDR, bootstrap data \cite{Henriksson:2022gpa,Bonanno:2022ztf}, and resummed $\varepsilon$-expansion \cite{Bonanno:2022ztf} ($\varepsilon$-exp., crosses), which gauges the uncertainty of the benchmark; the one-loop curves leave the frame early.}\label{tab:dscan}
\end{table*}

\subsection*{\color{teal}{\tt Ising} between four and two dimensions}\vspace{-0.2cm}

We next follow the {\tt Ising} fixed point from four to two dimensions, as done with the functional RG in \cite{Ballhausen:2003gx,Codello:2014yfa}, where precise benchmarks are available from the resummed $\varepsilon$-expansion \cite{LeGuillouZinnJustin1987,KompanietsWiese2020,Bonanno:2022ztf} and from the conformal bootstrap in fractional dimensions \cite{El-Showk:2013nia,CappelliMaffiOkuda2019,Henriksson:2022gpa}. The flow \eqref{essflow} is solved functionally for $2\le d\le 4$: the one-loop essential equation~\cite{FDRessential} has a singular point at $v'v'''=6$, and regularity there quantizes both the fixed point and its eigenvalues; the two-loop terms are added at first order. Figure~\ref{gamma12} and Table~\ref{tab:dscan} compare one- and two-loop with the bootstrap.

For $\nu$ the two-loop error is $-0.07\%$ at $d=3$, $-0.3\%$ at $d=2.6$ and $-0.9\%$ at $d=2.2$, against $-0.9\%$, $-2.1\%$ and $-4.5\%$ at one loop, and at $d=2$ we find $\nu=0.985$ against the exact $1$. For $\eta$ the two-loop result stays within $0.5\%$ of the bootstrap over the whole range $2.6\le d\le3.95$ and within $1.5\%$ down to $d=2.05$, while the one-loop one is $1$--$8\%$ below it, and at $d=2$ we find $\eta=0.246$ against $\tfrac14$. The right panel of Table~\ref{tab:dscan} shows the deviations from the polynomial fit of the bootstrap data of \cite{Bonanno:2022ztf}: for $d\ge3$ the two-loop ones, $|\delta\eta|<5\times10^{-5}$ and $|\delta\nu|<5\times10^{-4}$, are of the same size as the spread among the benchmarks themselves, e.g.\ between the resummed $\varepsilon$-expansion and the bootstrap, and below the uncertainty estimated in $d=3$; they should be read as agreement within the uncertainty, not as resolved differences. In the $(\gamma_1,\gamma_2)$ plane the two-loop trajectory lies on the bootstrap curve, within $1.4\times10^{-3}$ across it for $d\ge3$, and at the right place along it. The correction-to-scaling exponent behaves differently: at one loop $\omega$ is $0.007$--$0.020$ above the bootstrap for $2.6\le d\le3.5$, and the two-loop terms overshoot, by $0.014$ at $d=3$ and $0.049$ at $d=2.6$; below $d\simeq2.5$ the bootstrap $\omega$ rises steeply towards $2$ and both flows fall below it, $1.59$ and $1.50$ against $1.66$ at $d=2.2$; at $d=2$, $\omega$ moves from $1.79$ to $1.69$, against the exact value $2$.

The last point has a structural reason. In two dimensions $\omega=2$ is $\Delta_{T\bar T}-2$, where $T\bar T$ is built from the stress tensor, a four-derivative operator, while every potential operator has canonical dimension $0$. The corresponding eigen-operator must therefore rotate from $\phi^4$ at $d=4$ into $(\partial\phi)^4$-type structures at $d=2$, which the present theory space, $V(\phi)$ and $Z(\phi)$ through $f$, cannot follow. Reproducing $\omega=2$ at $d=2$ requires the essential scheme at order $\partial^4$, with the non-redundant coupling $W_c(\phi)(\partial\phi)^4$. A particularly stringent test will be the reconstruction beyond one-loop FDR \cite{FDRessential} of the spectrum, continuously in the dimension over the whole range $2\le d\le4$, with special care to level repulsion \cite{Henriksson:2022gpa}.
\subsection*{\color{teal}Looking ahead}\vspace{-0.2cm}

With respect to DR at a single critical dimension, three features of FDR at two loops are new. First, the poles of all even and odd critical dimensions are subtracted at once: the diagonal ones give the DR beta functions of every $d_c$, while the off-diagonal ones, generated by the counter-term insertion, subtract exactly the running produced by iterating the one-loop flow, Eq.~\eqref{mastertwo}. Second, summed over $d_c$, they give $d$-independent two-loop threshold functions, entire and in closed form. Third, the one-loop counter-term is a functional that contains every derivative operator: it enters the two-loop diagrams as an insertion, and the couplings it induces must be fed back, at their Gaussian values, for the flow to reproduce the universal LO {\tt Tricritical} and NLO {\tt Ising} data.

\smallskip
With this closure the two-loop essential flow follows the {\tt Ising} class over $2\le d\le4$: in $d=3$ we find $\eta=0.0364(15)$ and $\nu=0.6296(7)$, on the bootstrap values, while in $d=2$ we find $\nu=0.985$ and $\eta=0.246$, against the exact $1$ and $\tfrac14$. Two points remain open: the closure ambiguity of $\eta$, about $4\%$ at $d=3$, and the overshoot of $\omega$. Both call for the three-loop terms, and $\omega$ near $d=2$ also for the essential flow at order $\partial^4$, with $W_c$ kept dynamical. A similar improvement is expected for the {\tt O(N)} models \cite{Beretta:2026avu}, for the {\tt Lee-Yang} class \cite{FDRLeeYang} and for the conformal minimal models in two dimensions \cite{Defenu:2017dec,FDRessential}, already described at one loop. The extension to multi-field scalar and fermionic theories is straightforward.

\smallskip
FDR beyond one loop amounts to a profound rethinking of dimensional regularization and of its role in perturbation theory. The consistent subtraction of all the poles in the complex dimension plane turns DR into a functional renormalization group defined at every loop order, which, as our application shows, reaches well beyond the traditional range of applicability of the $\varepsilon$-expansion. The consequences of this rethinking, not only for critical phenomena but throughout quantum field theory and its applications, from condensed matter to gauge theories, from high-energy physics to gravity, are now open to exploration. 

\subsection*{\color{teal}Acknowledgments}\vspace{-0.2cm}

The author thanks Gian Paolo Vacca for useful and inspiring feedback, and gratefully acknowledges financial and computational support from the CSIC grant I+D-2022-22520220100174UD. The author acknowledges the use of Claude and DeepSeek for assistance in deriving and double-checking analytical formulas and the series expansions of the threshold functions, for support in the numerical analysis of the fixed-point equations, and for general editing and proofreading of the manuscript.

\bibliography{references}

\begin{thebibliography}{59}\makeatletter
\providecommand \@ifxundefined [1]{\@ifx{#1\undefined}
}\providecommand \@ifnum [1]{\ifnum #1\expandafter \@firstoftwo
 \else \expandafter \@secondoftwo
 \fi
}\providecommand \@ifx [1]{\ifx #1\expandafter \@firstoftwo
 \else \expandafter \@secondoftwo
 \fi
}\providecommand \natexlab [1]{#1}\providecommand \enquote  [1]{``#1''}\providecommand \bibnamefont  [1]{#1}\providecommand \bibfnamefont [1]{#1}\providecommand \citenamefont [1]{#1}\providecommand \href@noop [0]{\@secondoftwo}\providecommand \href [0]{\begingroup \@sanitize@url \@href}\providecommand \@href[1]{\@@startlink{#1}\@@href}\providecommand \@@href[1]{\endgroup#1\@@endlink}\providecommand \@sanitize@url [0]{\catcode `\\12\catcode `\$12\catcode
  `\&12\catcode `\#12\catcode `\^12\catcode `\_12\catcode `\%12\relax}\providecommand \@@startlink[1]{}\providecommand \@@endlink[0]{}\providecommand \url  [0]{\begingroup\@sanitize@url \@url }\providecommand \@url [1]{\endgroup\@href {#1}{\urlprefix }}\providecommand \urlprefix  [0]{URL }\providecommand \Eprint [0]{\href }\providecommand \doibase [0]{https://doi.org/}\providecommand \selectlanguage [0]{\@gobble}\providecommand \bibinfo  [0]{\@secondoftwo}\providecommand \bibfield  [0]{\@secondoftwo}\providecommand \translation [1]{[#1]}\providecommand \BibitemOpen [0]{}\providecommand \bibitemStop [0]{}\providecommand \bibitemNoStop [0]{.\EOS\space}\providecommand \EOS [0]{\spacefactor3000\relax}\providecommand \BibitemShut  [1]{\csname bibitem#1\endcsname}\let\auto@bib@innerbib\@empty
\bibitem [{\citenamefont {Bollini}\ and\ \citenamefont
  {Giambiagi}(1972)}]{Bollini:1972ui}\BibitemOpen
  \bibfield  {author} {\bibinfo {author} {\bibfnamefont {C.~G.}\ \bibnamefont
  {Bollini}}\ and\ \bibinfo {author} {\bibfnamefont {J.~J.}\ \bibnamefont
  {Giambiagi}},\ }\bibfield  {title} {\bibinfo {title} {Dimensional
  renormalization: The number of dimensions as a regularizing parameter},\
  }\href {https://doi.org/10.1007/BF02895558} {\bibfield  {journal} {\bibinfo
  {journal} {Nuovo Cim. B}\ }\textbf {\bibinfo {volume} {12}},\ \bibinfo
  {pages} {20} (\bibinfo {year} {1972})}\BibitemShut {NoStop}\bibitem [{\citenamefont {Cicuta}\ and\ \citenamefont
  {Montaldi}(1972)}]{Cicuta:1972jf}\BibitemOpen
  \bibfield  {author} {\bibinfo {author} {\bibfnamefont {G.~M.}\ \bibnamefont
  {Cicuta}}\ and\ \bibinfo {author} {\bibfnamefont {E.}~\bibnamefont
  {Montaldi}},\ }\bibfield  {title} {\bibinfo {title} {Analytic renormalization
  via continuous space dimension},\ }\href {https://doi.org/10.1007/BF02756527}
  {\bibfield  {journal} {\bibinfo  {journal} {Lett. Nuovo Cim.}\ }\textbf
  {\bibinfo {volume} {4}},\ \bibinfo {pages} {329} (\bibinfo {year}
  {1972})}\BibitemShut {NoStop}\bibitem [{\citenamefont {'t~Hooft}\ and\ \citenamefont
  {Veltman}(1972)}]{tHooft:1972tcz}\BibitemOpen
  \bibfield  {author} {\bibinfo {author} {\bibfnamefont {G.}~\bibnamefont
  {'t~Hooft}}\ and\ \bibinfo {author} {\bibfnamefont {M.~J.~G.}\ \bibnamefont
  {Veltman}},\ }\bibfield  {title} {\bibinfo {title} {Regularization and
  renormalization of gauge fields},\ }\href
  {https://doi.org/10.1016/0550-3213(72)90279-9} {\bibfield  {journal}
  {\bibinfo  {journal} {Nucl. Phys. B}\ }\textbf {\bibinfo {volume} {44}},\
  \bibinfo {pages} {189} (\bibinfo {year} {1972})}\BibitemShut {NoStop}\bibitem [{\citenamefont {'t~Hooft}(1973)}]{tHooft:1973mfk}\BibitemOpen
  \bibfield  {author} {\bibinfo {author} {\bibfnamefont {G.}~\bibnamefont
  {'t~Hooft}},\ }\bibfield  {title} {\bibinfo {title} {Dimensional
  regularization and the renormalization group},\ }\href
  {https://doi.org/10.1016/0550-3213(73)90376-3} {\bibfield  {journal}
  {\bibinfo  {journal} {Nucl. Phys. B}\ }\textbf {\bibinfo {volume} {61}},\
  \bibinfo {pages} {455} (\bibinfo {year} {1973})}\BibitemShut {NoStop}\bibitem [{\citenamefont {Weinberg}(2005)}]{Weinberg:1995mt}\BibitemOpen
  \bibfield  {author} {\bibinfo {author} {\bibfnamefont {S.}~\bibnamefont
  {Weinberg}},\ }\href {https://doi.org/10.1017/CBO9781139644167} {\emph
  {\bibinfo {title} {The Quantum theory of fields. Vol. 1: Foundations}}}\
  (\bibinfo  {publisher} {Cambridge University Press},\ \bibinfo {year}
  {2005})\BibitemShut {NoStop}\bibitem [{\citenamefont {Wilson}\ and\ \citenamefont
  {Fisher}(1972)}]{Wilson:1971dc}\BibitemOpen
  \bibfield  {author} {\bibinfo {author} {\bibfnamefont {K.~G.}\ \bibnamefont
  {Wilson}}\ and\ \bibinfo {author} {\bibfnamefont {M.~E.}\ \bibnamefont
  {Fisher}},\ }\bibfield  {title} {\bibinfo {title} {Critical exponents in 3.99
  dimensions},\ }\href {https://doi.org/10.1103/PhysRevLett.28.240} {\bibfield
  {journal} {\bibinfo  {journal} {Phys. Rev. Lett.}\ }\textbf {\bibinfo
  {volume} {28}},\ \bibinfo {pages} {240} (\bibinfo {year} {1972})}\BibitemShut
  {NoStop}\bibitem [{\citenamefont {Wilson}\ and\ \citenamefont
  {Kogut}(1974)}]{Wilson:1973jj}\BibitemOpen
  \bibfield  {author} {\bibinfo {author} {\bibfnamefont {K.~G.}\ \bibnamefont
  {Wilson}}\ and\ \bibinfo {author} {\bibfnamefont {J.~B.}\ \bibnamefont
  {Kogut}},\ }\bibfield  {title} {\bibinfo {title} {The renormalization group
  and the epsilon expansion},\ }\href
  {https://doi.org/10.1016/0370-1573(74)90023-4} {\bibfield  {journal}
  {\bibinfo  {journal} {Phys. Rept.}\ }\textbf {\bibinfo {volume} {12}},\
  \bibinfo {pages} {75} (\bibinfo {year} {1974})}\BibitemShut {NoStop}\bibitem [{\citenamefont {Zinn-Justin}(2002)}]{Zinn-Justin:2002ecy}\BibitemOpen
  \bibfield  {author} {\bibinfo {author} {\bibfnamefont {J.}~\bibnamefont
  {Zinn-Justin}},\ }\href@noop {} {\emph {\bibinfo {title} {Quantum field
  theory and critical phenomena}}},\ \bibinfo {edition} {4th}\ ed.,\ \bibinfo
  {series} {Int. Ser. Monogr. Phys.}, Vol.\ \bibinfo {volume} {113}\ (\bibinfo
  {publisher} {Oxford University Press},\ \bibinfo {address} {Oxford},\
  \bibinfo {year} {2002})\BibitemShut {NoStop}\bibitem [{\citenamefont {Pelissetto}\ and\ \citenamefont
  {Vicari}(2002)}]{Pelissetto:2000ek}\BibitemOpen
  \bibfield  {author} {\bibinfo {author} {\bibfnamefont {A.}~\bibnamefont
  {Pelissetto}}\ and\ \bibinfo {author} {\bibfnamefont {E.}~\bibnamefont
  {Vicari}},\ }\bibfield  {title} {\bibinfo {title} {Critical phenomena and
  renormalization group theory},\ }\href
  {https://doi.org/10.1016/S0370-1573(02)00219-3} {\bibfield  {journal}
  {\bibinfo  {journal} {Phys. Rept.}\ }\textbf {\bibinfo {volume} {368}},\
  \bibinfo {pages} {549} (\bibinfo {year} {2002})},\ \Eprint
  {https://arxiv.org/abs/cond-mat/0012164} {arXiv:cond-mat/0012164}
  \BibitemShut {NoStop}\bibitem [{\citenamefont {Kompaniets}\ and\ \citenamefont
  {Panzer}(2017)}]{KompanietsPanzer2017}\BibitemOpen
  \bibfield  {author} {\bibinfo {author} {\bibfnamefont {M.~V.}\ \bibnamefont
  {Kompaniets}}\ and\ \bibinfo {author} {\bibfnamefont {E.}~\bibnamefont
  {Panzer}},\ }\bibfield  {title} {\bibinfo {title} {Minimally subtracted six
  loop renormalization of {$O(n)$}-symmetric $\phi^4$ theory and critical
  exponents},\ }\href {https://doi.org/10.1103/PhysRevD.96.036016} {\bibfield
  {journal} {\bibinfo  {journal} {Phys. Rev. D}\ }\textbf {\bibinfo {volume}
  {96}},\ \bibinfo {pages} {036016} (\bibinfo {year} {2017})},\ \Eprint
  {https://arxiv.org/abs/1705.06483} {arXiv:1705.06483 [hep-th]} \BibitemShut
  {NoStop}\bibitem [{\citenamefont {Polchinski}(1984)}]{Polchinski:1983gv}\BibitemOpen
  \bibfield  {author} {\bibinfo {author} {\bibfnamefont {J.}~\bibnamefont
  {Polchinski}},\ }\bibfield  {title} {\bibinfo {title} {Renormalization and
  effective lagrangians},\ }\href
  {https://doi.org/10.1016/0550-3213(84)90287-6} {\bibfield  {journal}
  {\bibinfo  {journal} {Nucl. Phys. B}\ }\textbf {\bibinfo {volume} {231}},\
  \bibinfo {pages} {269} (\bibinfo {year} {1984})}\BibitemShut {NoStop}\bibitem [{\citenamefont {Wetterich}(1991)}]{Wetterich:1989xg}\BibitemOpen
  \bibfield  {author} {\bibinfo {author} {\bibfnamefont {C.}~\bibnamefont
  {Wetterich}},\ }\bibfield  {title} {\bibinfo {title} {Average action and the
  renormalization group equations},\ }\href
  {https://doi.org/10.1016/0550-3213(91)90099-J} {\bibfield  {journal}
  {\bibinfo  {journal} {Nucl. Phys. B}\ }\textbf {\bibinfo {volume} {352}},\
  \bibinfo {pages} {529} (\bibinfo {year} {1991})}\BibitemShut {NoStop}\bibitem [{\citenamefont {Wetterich}(1993)}]{Wetterich:1992yh}\BibitemOpen
  \bibfield  {author} {\bibinfo {author} {\bibfnamefont {C.}~\bibnamefont
  {Wetterich}},\ }\bibfield  {title} {\bibinfo {title} {Exact evolution
  equation for the effective potential},\ }\href
  {https://doi.org/10.1016/0370-2693(93)90726-X} {\bibfield  {journal}
  {\bibinfo  {journal} {Phys. Lett. B}\ }\textbf {\bibinfo {volume} {301}},\
  \bibinfo {pages} {90} (\bibinfo {year} {1993})},\ \Eprint
  {https://arxiv.org/abs/1710.05815} {arXiv:1710.05815} \BibitemShut {NoStop}\bibitem [{\citenamefont {Morris}(1994)}]{Morris:1993qb}\BibitemOpen
  \bibfield  {author} {\bibinfo {author} {\bibfnamefont {T.~R.}\ \bibnamefont
  {Morris}},\ }\bibfield  {title} {\bibinfo {title} {The exact renormalization
  group and approximate solutions},\ }\href
  {https://doi.org/10.1142/S0217751X94000972} {\bibfield  {journal} {\bibinfo
  {journal} {Int. J. Mod. Phys. A}\ }\textbf {\bibinfo {volume} {9}},\ \bibinfo
  {pages} {2411} (\bibinfo {year} {1994})},\ \Eprint
  {https://arxiv.org/abs/hep-ph/9308265} {arXiv:hep-ph/9308265} \BibitemShut
  {NoStop}\bibitem [{\citenamefont {Berges}\ \emph {et~al.}(2002)\citenamefont {Berges},
  \citenamefont {Tetradis},\ and\ \citenamefont {Wetterich}}]{Berges}\BibitemOpen
  \bibfield  {author} {\bibinfo {author} {\bibfnamefont {J.}~\bibnamefont
  {Berges}}, \bibinfo {author} {\bibfnamefont {N.}~\bibnamefont {Tetradis}},\
  and\ \bibinfo {author} {\bibfnamefont {C.}~\bibnamefont {Wetterich}},\
  }\bibfield  {title} {\bibinfo {title} {Non-perturbative renormalization flow
  in quantum field theory and statistical physics},\ }\href@noop {} {\bibfield
  {journal} {\bibinfo  {journal} {Phys. Rept.}\ }\textbf {\bibinfo {volume}
  {363}},\ \bibinfo {pages} {223} (\bibinfo {year} {2002})},\ \Eprint
  {https://arxiv.org/abs/hep-ph/0005122} {arXiv:hep-ph/0005122} \BibitemShut
  {NoStop}\bibitem [{\citenamefont {Dupuis}\ \emph {et~al.}(2021)\citenamefont {Dupuis},
  \citenamefont {Canet}, \citenamefont {Eichhorn}, \citenamefont {Metzner},
  \citenamefont {Pawlowski}, \citenamefont {Tissier},\ and\ \citenamefont
  {Wschebor}}]{Dupuis:2020fhh}\BibitemOpen
  \bibfield  {author} {\bibinfo {author} {\bibfnamefont {N.}~\bibnamefont
  {Dupuis}}, \bibinfo {author} {\bibfnamefont {L.}~\bibnamefont {Canet}},
  \bibinfo {author} {\bibfnamefont {A.}~\bibnamefont {Eichhorn}}, \bibinfo
  {author} {\bibfnamefont {W.}~\bibnamefont {Metzner}}, \bibinfo {author}
  {\bibfnamefont {J.~M.}\ \bibnamefont {Pawlowski}}, \bibinfo {author}
  {\bibfnamefont {M.}~\bibnamefont {Tissier}},\ and\ \bibinfo {author}
  {\bibfnamefont {N.}~\bibnamefont {Wschebor}},\ }\bibfield  {title} {\bibinfo
  {title} {The nonperturbative functional renormalization group and its
  applications},\ }\href {https://doi.org/10.1016/j.physrep.2021.01.001}
  {\bibfield  {journal} {\bibinfo  {journal} {Phys. Rept.}\ }\textbf {\bibinfo
  {volume} {910}},\ \bibinfo {pages} {1} (\bibinfo {year} {2021})},\ \Eprint
  {https://arxiv.org/abs/2006.04853} {arXiv:2006.04853} \BibitemShut {NoStop}\bibitem [{\citenamefont {Beretta}\ and\ \citenamefont
  {Codello}(2026{\natexlab{a}})}]{Beretta:2026zcy}\BibitemOpen
  \bibfield  {author} {\bibinfo {author} {\bibfnamefont {P.}~\bibnamefont
  {Beretta}}\ and\ \bibinfo {author} {\bibfnamefont {A.}~\bibnamefont
  {Codello}},\ }\href@noop {} {\bibinfo {title} {Rethinking dimensional
  regularization in critical phenomena}} (\bibinfo {year}
  {2026}{\natexlab{a}}),\ \bibinfo {note} {accepted for publication in EPL},\
  \Eprint {https://arxiv.org/abs/2604.25103} {arXiv:2604.25103 [hep-th]}
  \BibitemShut {NoStop}\bibitem [{\citenamefont {Beretta}\ and\ \citenamefont
  {Codello}(2026{\natexlab{b}})}]{Beretta:2026avu}\BibitemOpen
  \bibfield  {author} {\bibinfo {author} {\bibfnamefont {P.}~\bibnamefont
  {Beretta}}\ and\ \bibinfo {author} {\bibfnamefont {A.}~\bibnamefont
  {Codello}},\ }\href@noop {} {\bibinfo {title} {Functional dimensional
  regularization for {O(N)} models}} (\bibinfo {year} {2026}{\natexlab{b}}),\
  \Eprint {https://arxiv.org/abs/2604.26207} {arXiv:2604.26207 [hep-th]}
  \BibitemShut {NoStop}\bibitem [{\citenamefont {Beretta}\ and\ \citenamefont
  {Codello}(2026{\natexlab{c}})}]{FDR}\BibitemOpen
  \bibfield  {author} {\bibinfo {author} {\bibfnamefont {P.}~\bibnamefont
  {Beretta}}\ and\ \bibinfo {author} {\bibfnamefont {A.}~\bibnamefont
  {Codello}},\ }\href@noop {} {\bibinfo {title} {Functional dimensional
  regularization}} (\bibinfo {year} {2026}{\natexlab{c}}),\ \Eprint
  {https://arxiv.org/abs/2609.25238} {arXiv:2609.25238} \BibitemShut {NoStop}\bibitem [{\citenamefont {Beretta}\ and\ \citenamefont
  {Codello}(2026{\natexlab{d}})}]{FDR2d}\BibitemOpen
  \bibfield  {author} {\bibinfo {author} {\bibfnamefont {P.}~\bibnamefont
  {Beretta}}\ and\ \bibinfo {author} {\bibfnamefont {A.}~\bibnamefont
  {Codello}},\ }\bibfield  {title} {\bibinfo {title} {The landscape of unitary
  minimal models}} (\bibinfo {year} {2026}{\natexlab{d}}),\ \bibinfo {note} {in
  preparation}\BibitemShut {NoStop}\bibitem [{\citenamefont {Beretta}\ \emph {et~al.}(2026)\citenamefont
  {Beretta}, \citenamefont {S\'anchez-Villalobos},\ and\ \citenamefont
  {Codello}}]{FDRLeeYang}\BibitemOpen
  \bibfield  {author} {\bibinfo {author} {\bibfnamefont {P.}~\bibnamefont
  {Beretta}}, \bibinfo {author} {\bibfnamefont {C.~A.}\ \bibnamefont
  {S\'anchez-Villalobos}},\ and\ \bibinfo {author} {\bibfnamefont
  {A.}~\bibnamefont {Codello}},\ }\href@noop {} {\bibinfo {title} {Functional
  dimensional regularization for the {Lee-Yang} model}} (\bibinfo {year}
  {2026}),\ \Eprint {https://arxiv.org/abs/2611.03318} {arXiv:2611.03318
  [hep-th]} \BibitemShut {NoStop}\bibitem [{\citenamefont {Papenbrock}\ and\ \citenamefont
  {Wetterich}(1995)}]{Papenbrock:1994kf}\BibitemOpen
  \bibfield  {author} {\bibinfo {author} {\bibfnamefont {T.}~\bibnamefont
  {Papenbrock}}\ and\ \bibinfo {author} {\bibfnamefont {C.}~\bibnamefont
  {Wetterich}},\ }\bibfield  {title} {\bibinfo {title} {Two loop results from
  one loop computations and nonperturbative solutions of exact evolution
  equations},\ }\href {https://doi.org/10.1007/BF01556140} {\bibfield
  {journal} {\bibinfo  {journal} {Z. Phys. C}\ }\textbf {\bibinfo {volume}
  {65}},\ \bibinfo {pages} {519} (\bibinfo {year} {1995})},\ \Eprint
  {https://arxiv.org/abs/hep-th/9403164} {arXiv:hep-th/9403164} \BibitemShut
  {NoStop}\bibitem [{\citenamefont {Morris}\ and\ \citenamefont
  {Tighe}(1999)}]{Morris:1999ba}\BibitemOpen
  \bibfield  {author} {\bibinfo {author} {\bibfnamefont {T.~R.}\ \bibnamefont
  {Morris}}\ and\ \bibinfo {author} {\bibfnamefont {J.~F.}\ \bibnamefont
  {Tighe}},\ }\bibfield  {title} {\bibinfo {title} {Convergence of derivative
  expansions of the renormalization group},\ }\href
  {https://doi.org/10.1088/1126-6708/1999/08/007} {\bibfield  {journal}
  {\bibinfo  {journal} {JHEP}\ }\textbf {\bibinfo {volume} {1999}}\bibfield
  {number} {\bibinfo  {number} { (08)},\ \bibinfo {pages} {007}},\ }\Eprint
  {https://arxiv.org/abs/hep-th/9906166} {arXiv:hep-th/9906166} \BibitemShut
  {NoStop}\bibitem [{\citenamefont {Codello}\ \emph {et~al.}(2014)\citenamefont
  {Codello}, \citenamefont {Demmel},\ and\ \citenamefont
  {Zanusso}}]{Codello:2013bra}\BibitemOpen
  \bibfield  {author} {\bibinfo {author} {\bibfnamefont {A.}~\bibnamefont
  {Codello}}, \bibinfo {author} {\bibfnamefont {M.}~\bibnamefont {Demmel}},\
  and\ \bibinfo {author} {\bibfnamefont {O.}~\bibnamefont {Zanusso}},\
  }\bibfield  {title} {\bibinfo {title} {Scheme dependence and universality in
  the functional renormalization group},\ }\href
  {https://doi.org/10.1103/PhysRevD.90.027701} {\bibfield  {journal} {\bibinfo
  {journal} {Phys. Rev. D}\ }\textbf {\bibinfo {volume} {90}},\ \bibinfo
  {pages} {027701} (\bibinfo {year} {2014})},\ \Eprint
  {https://arxiv.org/abs/1310.7625} {arXiv:1310.7625} \BibitemShut {NoStop}\bibitem [{\citenamefont {Baldazzi}\ \emph
  {et~al.}(2021{\natexlab{a}})\citenamefont {Baldazzi}, \citenamefont
  {Percacci},\ and\ \citenamefont {Zambelli}}]{Baldazzi:2020vxk}\BibitemOpen
  \bibfield  {author} {\bibinfo {author} {\bibfnamefont {A.}~\bibnamefont
  {Baldazzi}}, \bibinfo {author} {\bibfnamefont {R.}~\bibnamefont {Percacci}},\
  and\ \bibinfo {author} {\bibfnamefont {L.}~\bibnamefont {Zambelli}},\
  }\bibfield  {title} {\bibinfo {title} {Functional renormalization and the
  $\overline{\text{ms}}$ scheme},\ }\href
  {https://doi.org/10.1103/PhysRevD.103.076012} {\bibfield  {journal} {\bibinfo
   {journal} {Phys. Rev. D}\ }\textbf {\bibinfo {volume} {103}},\ \bibinfo
  {pages} {076012} (\bibinfo {year} {2021}{\natexlab{a}})},\ \Eprint
  {https://arxiv.org/abs/2009.03255} {arXiv:2009.03255} \BibitemShut {NoStop}\bibitem [{\citenamefont {Baldazzi}\ \emph
  {et~al.}(2021{\natexlab{b}})\citenamefont {Baldazzi}, \citenamefont
  {Percacci},\ and\ \citenamefont {Zambelli}}]{Baldazzi:2021guw}\BibitemOpen
  \bibfield  {author} {\bibinfo {author} {\bibfnamefont {A.}~\bibnamefont
  {Baldazzi}}, \bibinfo {author} {\bibfnamefont {R.}~\bibnamefont {Percacci}},\
  and\ \bibinfo {author} {\bibfnamefont {L.}~\bibnamefont {Zambelli}},\
  }\bibfield  {title} {\bibinfo {title} {Limit of vanishing regulator in the
  functional renormalization group},\ }\href
  {https://doi.org/10.1103/PhysRevD.104.076026} {\bibfield  {journal} {\bibinfo
   {journal} {Phys. Rev. D}\ }\textbf {\bibinfo {volume} {104}},\ \bibinfo
  {pages} {076026} (\bibinfo {year} {2021}{\natexlab{b}})},\ \Eprint
  {https://arxiv.org/abs/2105.05778} {arXiv:2105.05778} \BibitemShut {NoStop}\bibitem [{\citenamefont {Kluth}(2025)}]{Kluth:2024lar}\BibitemOpen
  \bibfield  {author} {\bibinfo {author} {\bibfnamefont {Y.}~\bibnamefont
  {Kluth}},\ }\bibfield  {title} {\bibinfo {title} {Fixed points of quantum
  gravity from dimensional regularization},\ }\href
  {https://doi.org/10.1103/PhysRevD.111.106010} {\bibfield  {journal} {\bibinfo
   {journal} {Phys. Rev. D}\ }\textbf {\bibinfo {volume} {111}},\ \bibinfo
  {pages} {106010} (\bibinfo {year} {2025})},\ \Eprint
  {https://arxiv.org/abs/2409.09252} {arXiv:2409.09252 [hep-th]} \BibitemShut
  {NoStop}\bibitem [{\citenamefont {Kluth}(2026)}]{Kluth:2026djl}\BibitemOpen
  \bibfield  {author} {\bibinfo {author} {\bibfnamefont {Y.}~\bibnamefont
  {Kluth}},\ }\href {https://arxiv.org/abs/2604.23526} {\bibinfo {title}
  {Smooth threshold effects from dimensional regularization}} (\bibinfo {year}
  {2026}),\ \Eprint {https://arxiv.org/abs/2604.23526} {arXiv:2604.23526
  [hep-th]} \BibitemShut {NoStop}\bibitem [{\citenamefont {Baldazzi}\ \emph {et~al.}(2022)\citenamefont
  {Baldazzi}, \citenamefont {Zinati},\ and\ \citenamefont
  {Falls}}]{Baldazzi:2021ydj}\BibitemOpen
  \bibfield  {author} {\bibinfo {author} {\bibfnamefont {A.}~\bibnamefont
  {Baldazzi}}, \bibinfo {author} {\bibfnamefont {R.~B.~A.}\ \bibnamefont
  {Zinati}},\ and\ \bibinfo {author} {\bibfnamefont {K.}~\bibnamefont
  {Falls}},\ }\bibfield  {title} {\bibinfo {title} {Essential renormalisation
  group},\ }\href {https://doi.org/10.21468/SciPostPhys.13.4.085} {\bibfield
  {journal} {\bibinfo  {journal} {SciPost Phys.}\ }\textbf {\bibinfo {volume}
  {13}},\ \bibinfo {pages} {085} (\bibinfo {year} {2022})},\ \Eprint
  {https://arxiv.org/abs/2105.11482} {arXiv:2105.11482} \BibitemShut {NoStop}\bibitem [{\citenamefont {Baldazzi}\ and\ \citenamefont
  {Falls}(2021)}]{Baldazzi:2021orb}\BibitemOpen
  \bibfield  {author} {\bibinfo {author} {\bibfnamefont {A.}~\bibnamefont
  {Baldazzi}}\ and\ \bibinfo {author} {\bibfnamefont {K.}~\bibnamefont
  {Falls}},\ }\bibfield  {title} {\bibinfo {title} {Essential quantum
  {E}instein gravity},\ }\href@noop {} {\bibfield  {journal} {\bibinfo
  {journal} {Universe}\ }\textbf {\bibinfo {volume} {7}},\ \bibinfo {pages}
  {294} (\bibinfo {year} {2021})},\ \Eprint {https://arxiv.org/abs/2107.00671}
  {arXiv:2107.00671} \BibitemShut {NoStop}\bibitem [{\citenamefont {Codello}(2026{\natexlab{a}})}]{FDRessential}\BibitemOpen
  \bibfield  {author} {\bibinfo {author} {\bibfnamefont {A.}~\bibnamefont
  {Codello}},\ }\href@noop {} {\bibinfo {title} {Conformal minimal models from
  functional dimensional regularization}} (\bibinfo {year}
  {2026}{\natexlab{a}}),\ \Eprint {https://arxiv.org/abs/2611.39085}
  {arXiv:2611.39085 [hep-th]} \BibitemShut {NoStop}\bibitem [{\citenamefont {Kos}\ \emph {et~al.}(2016)\citenamefont {Kos},
  \citenamefont {Poland}, \citenamefont {Simmons-Duffin},\ and\ \citenamefont
  {Vichi}}]{Kos2016}\BibitemOpen
  \bibfield  {author} {\bibinfo {author} {\bibfnamefont {F.}~\bibnamefont
  {Kos}}, \bibinfo {author} {\bibfnamefont {D.}~\bibnamefont {Poland}},
  \bibinfo {author} {\bibfnamefont {D.}~\bibnamefont {Simmons-Duffin}},\ and\
  \bibinfo {author} {\bibfnamefont {A.}~\bibnamefont {Vichi}},\ }\bibfield
  {title} {\bibinfo {title} {Precision islands in the {Ising} and {$O(N)$}
  models},\ }\href {https://doi.org/10.1007/JHEP08(2016)036} {\bibfield
  {journal} {\bibinfo  {journal} {JHEP}\ }\textbf {\bibinfo {volume}
  {2016}}\bibfield  {number} {\bibinfo  {number} { (08)},\ \bibinfo {pages}
  {036}},\ }\Eprint {https://arxiv.org/abs/1603.04436} {arXiv:1603.04436
  [hep-th]} \BibitemShut {NoStop}\bibitem [{\citenamefont {Chang}\ \emph {et~al.}(2025)\citenamefont {Chang},
  \citenamefont {Dommes}, \citenamefont {Erramilli}, \citenamefont {Homrich},
  \citenamefont {Kravchuk}, \citenamefont {Liu}, \citenamefont {Mitchell},
  \citenamefont {Poland},\ and\ \citenamefont
  {Simmons-Duffin}}]{Chang:2024whx}\BibitemOpen
  \bibfield  {author} {\bibinfo {author} {\bibfnamefont {C.-H.}\ \bibnamefont
  {Chang}}, \bibinfo {author} {\bibfnamefont {V.}~\bibnamefont {Dommes}},
  \bibinfo {author} {\bibfnamefont {R.~S.}\ \bibnamefont {Erramilli}}, \bibinfo
  {author} {\bibfnamefont {A.}~\bibnamefont {Homrich}}, \bibinfo {author}
  {\bibfnamefont {P.}~\bibnamefont {Kravchuk}}, \bibinfo {author}
  {\bibfnamefont {A.}~\bibnamefont {Liu}}, \bibinfo {author} {\bibfnamefont
  {M.~S.}\ \bibnamefont {Mitchell}}, \bibinfo {author} {\bibfnamefont
  {D.}~\bibnamefont {Poland}},\ and\ \bibinfo {author} {\bibfnamefont
  {D.}~\bibnamefont {Simmons-Duffin}},\ }\bibfield  {title} {\bibinfo {title}
  {Bootstrapping the 3d {Ising} stress tensor},\ }\href
  {https://doi.org/10.1007/JHEP03(2025)136} {\bibfield  {journal} {\bibinfo
  {journal} {JHEP}\ }\textbf {\bibinfo {volume} {2025}}\bibfield  {number}
  {\bibinfo  {number} { (03)},\ \bibinfo {pages} {136}},\ }\Eprint
  {https://arxiv.org/abs/2411.15300} {arXiv:2411.15300} \BibitemShut {NoStop}\bibitem [{\citenamefont {Balog}\ \emph {et~al.}(2019)\citenamefont {Balog},
  \citenamefont {Chat\'e}, \citenamefont {Delamotte}, \citenamefont
  {Marohnic},\ and\ \citenamefont {Wschebor}}]{Balog:2019rrg}\BibitemOpen
  \bibfield  {author} {\bibinfo {author} {\bibfnamefont {I.}~\bibnamefont
  {Balog}}, \bibinfo {author} {\bibfnamefont {H.}~\bibnamefont {Chat\'e}},
  \bibinfo {author} {\bibfnamefont {B.}~\bibnamefont {Delamotte}}, \bibinfo
  {author} {\bibfnamefont {M.}~\bibnamefont {Marohnic}},\ and\ \bibinfo
  {author} {\bibfnamefont {N.}~\bibnamefont {Wschebor}},\ }\bibfield  {title}
  {\bibinfo {title} {Convergence of nonperturbative approximations to the
  renormalization group},\ }\href
  {https://doi.org/10.1103/PhysRevLett.123.240604} {\bibfield  {journal}
  {\bibinfo  {journal} {Phys. Rev. Lett.}\ }\textbf {\bibinfo {volume} {123}},\
  \bibinfo {pages} {240604} (\bibinfo {year} {2019})},\ \Eprint
  {https://arxiv.org/abs/1907.01829} {arXiv:1907.01829} \BibitemShut {NoStop}\bibitem [{\citenamefont {Polsi}\ \emph {et~al.}(2020)\citenamefont {Polsi},
  \citenamefont {Balog}, \citenamefont {Tissier},\ and\ \citenamefont
  {Wschebor}}]{DePolsi:2020pjk}\BibitemOpen
  \bibfield  {author} {\bibinfo {author} {\bibfnamefont {G.~D.}\ \bibnamefont
  {Polsi}}, \bibinfo {author} {\bibfnamefont {I.}~\bibnamefont {Balog}},
  \bibinfo {author} {\bibfnamefont {M.}~\bibnamefont {Tissier}},\ and\ \bibinfo
  {author} {\bibfnamefont {N.}~\bibnamefont {Wschebor}},\ }\bibfield  {title}
  {\bibinfo {title} {Precision calculation of critical exponents in the {O(N)}
  universality classes with the nonperturbative renormalization group},\ }\href
  {https://doi.org/10.1103/PhysRevE.101.042113} {\bibfield  {journal} {\bibinfo
   {journal} {Phys. Rev. E}\ }\textbf {\bibinfo {volume} {101}},\ \bibinfo
  {pages} {042113} (\bibinfo {year} {2020})},\ \Eprint
  {https://arxiv.org/abs/2001.07525} {arXiv:2001.07525} \BibitemShut {NoStop}\bibitem [{\citenamefont {Codello}(2026{\natexlab{b}})}]{FDR2Lbis}\BibitemOpen
  \bibfield  {author} {\bibinfo {author} {\bibfnamefont {A.}~\bibnamefont
  {Codello}},\ }\bibfield  {title} {\bibinfo {title} {Functional dimensional
  regularization at two loops: {S}upplemental {M}aterial}} (\bibinfo {year}
  {2026}{\natexlab{b}}),\ \bibinfo {note} {in preparation}\BibitemShut
  {NoStop}\bibitem [{\citenamefont {O'Dwyer}\ and\ \citenamefont
  {Osborn}(2008)}]{ODwyer:2007brp}\BibitemOpen
  \bibfield  {author} {\bibinfo {author} {\bibfnamefont {J.}~\bibnamefont
  {O'Dwyer}}\ and\ \bibinfo {author} {\bibfnamefont {H.}~\bibnamefont
  {Osborn}},\ }\bibfield  {title} {\bibinfo {title} {Epsilon expansion for
  multicritical fixed points and exact renormalisation group equations},\
  }\href {https://doi.org/10.1016/j.aop.2007.10.005} {\bibfield  {journal}
  {\bibinfo  {journal} {Annals Phys.}\ }\textbf {\bibinfo {volume} {323}},\
  \bibinfo {pages} {1859} (\bibinfo {year} {2008})},\ \Eprint
  {https://arxiv.org/abs/0708.2697} {arXiv:0708.2697} \BibitemShut {NoStop}\bibitem [{\citenamefont {Codello}\ \emph {et~al.}(2018)\citenamefont
  {Codello}, \citenamefont {Safari}, \citenamefont {Vacca},\ and\ \citenamefont
  {Zanusso}}]{Codello:2017hhh}\BibitemOpen
  \bibfield  {author} {\bibinfo {author} {\bibfnamefont {A.}~\bibnamefont
  {Codello}}, \bibinfo {author} {\bibfnamefont {M.}~\bibnamefont {Safari}},
  \bibinfo {author} {\bibfnamefont {G.~P.}\ \bibnamefont {Vacca}},\ and\
  \bibinfo {author} {\bibfnamefont {O.}~\bibnamefont {Zanusso}},\ }\bibfield
  {title} {\bibinfo {title} {Functional perturbative rg and {CFT} data in the
  $\epsilon$-expansion},\ }\href
  {https://doi.org/10.1140/epjc/s10052-017-5505-2} {\bibfield  {journal}
  {\bibinfo  {journal} {Eur. Phys. J. C}\ }\textbf {\bibinfo {volume} {78}},\
  \bibinfo {pages} {30} (\bibinfo {year} {2018})},\ \Eprint
  {https://arxiv.org/abs/1705.05558} {arXiv:1705.05558} \BibitemShut {NoStop}\bibitem [{\citenamefont {Culumovic}\ \emph {et~al.}(1990)\citenamefont
  {Culumovic}, \citenamefont {Leblanc}, \citenamefont {Mann}, \citenamefont
  {McKeon},\ and\ \citenamefont {Sherry}}]{Culumovic:1990}\BibitemOpen
  \bibfield  {author} {\bibinfo {author} {\bibfnamefont {L.}~\bibnamefont
  {Culumovic}}, \bibinfo {author} {\bibfnamefont {M.}~\bibnamefont {Leblanc}},
  \bibinfo {author} {\bibfnamefont {R.~B.}\ \bibnamefont {Mann}}, \bibinfo
  {author} {\bibfnamefont {D.~G.~C.}\ \bibnamefont {McKeon}},\ and\ \bibinfo
  {author} {\bibfnamefont {T.~N.}\ \bibnamefont {Sherry}},\ }\bibfield  {title}
  {\bibinfo {title} {Operator regularization and multiloop {Green's}
  functions},\ }\href {https://doi.org/10.1103/PhysRevD.41.514} {\bibfield
  {journal} {\bibinfo  {journal} {Phys. Rev. D}\ }\textbf {\bibinfo {volume}
  {41}},\ \bibinfo {pages} {514} (\bibinfo {year} {1990})}\BibitemShut
  {NoStop}\bibitem [{\citenamefont {Davydychev}\ and\ \citenamefont
  {Tausk}(1993)}]{Davydychev:1992mt}\BibitemOpen
  \bibfield  {author} {\bibinfo {author} {\bibfnamefont {A.~I.}\ \bibnamefont
  {Davydychev}}\ and\ \bibinfo {author} {\bibfnamefont {J.~B.}\ \bibnamefont
  {Tausk}},\ }\bibfield  {title} {\bibinfo {title} {Two-loop self-energy
  diagrams with different masses and the momentum expansion},\ }\href
  {https://doi.org/10.1016/0550-3213(93)90338-P} {\bibfield  {journal}
  {\bibinfo  {journal} {Nucl. Phys. B}\ }\textbf {\bibinfo {volume} {397}},\
  \bibinfo {pages} {123} (\bibinfo {year} {1993})}\BibitemShut {NoStop}\bibitem [{\citenamefont {Groote}\ \emph {et~al.}(1999)\citenamefont {Groote},
  \citenamefont {K\"orner},\ and\ \citenamefont {Pivovarov}}]{Groote:1998ru}\BibitemOpen
  \bibfield  {author} {\bibinfo {author} {\bibfnamefont {S.}~\bibnamefont
  {Groote}}, \bibinfo {author} {\bibfnamefont {J.~G.}\ \bibnamefont
  {K\"orner}},\ and\ \bibinfo {author} {\bibfnamefont {A.~A.}\ \bibnamefont
  {Pivovarov}},\ }\bibfield  {title} {\bibinfo {title} {On the evaluation of
  sunset-type {Feynman} diagrams},\ }\href
  {https://doi.org/10.1016/S0550-3213(98)00812-8} {\bibfield  {journal}
  {\bibinfo  {journal} {Nucl. Phys. B}\ }\textbf {\bibinfo {volume} {542}},\
  \bibinfo {pages} {515} (\bibinfo {year} {1999})},\ \Eprint
  {https://arxiv.org/abs/hep-ph/9806402} {arXiv:hep-ph/9806402} \BibitemShut
  {NoStop}\bibitem [{\citenamefont {Ford}\ \emph {et~al.}(1992)\citenamefont {Ford},
  \citenamefont {Jack},\ and\ \citenamefont {Jones}}]{Ford:1992pn}\BibitemOpen
  \bibfield  {author} {\bibinfo {author} {\bibfnamefont {C.}~\bibnamefont
  {Ford}}, \bibinfo {author} {\bibfnamefont {I.}~\bibnamefont {Jack}},\ and\
  \bibinfo {author} {\bibfnamefont {D.~R.~T.}\ \bibnamefont {Jones}},\
  }\bibfield  {title} {\bibinfo {title} {The standard model effective potential
  at two loops},\ }\href@noop {} {\bibfield  {journal} {\bibinfo  {journal}
  {Nucl. Phys. B}\ }\textbf {\bibinfo {volume} {387}},\ \bibinfo {pages} {373}
  (\bibinfo {year} {1992})},\ \bibinfo {note} {[Erratum: Nucl. Phys. B 504, 551
  (1997)]},\ \Eprint {https://arxiv.org/abs/hep-ph/0111190}
  {arXiv:hep-ph/0111190} \BibitemShut {NoStop}\bibitem [{\citenamefont {Martin}(2002)}]{Martin:2001vx}\BibitemOpen
  \bibfield  {author} {\bibinfo {author} {\bibfnamefont {S.~P.}\ \bibnamefont
  {Martin}},\ }\bibfield  {title} {\bibinfo {title} {Two-loop effective
  potential for a general renormalizable theory and softly broken
  supersymmetry},\ }\href@noop {} {\bibfield  {journal} {\bibinfo  {journal}
  {Phys. Rev. D}\ }\textbf {\bibinfo {volume} {65}},\ \bibinfo {pages} {116003}
  (\bibinfo {year} {2002})},\ \Eprint {https://arxiv.org/abs/hep-ph/0111209}
  {arXiv:hep-ph/0111209} \BibitemShut {NoStop}\bibitem [{\citenamefont {Jack}\ and\ \citenamefont
  {Osborn}(1982)}]{Jack:1982hf}\BibitemOpen
  \bibfield  {author} {\bibinfo {author} {\bibfnamefont {I.}~\bibnamefont
  {Jack}}\ and\ \bibinfo {author} {\bibfnamefont {H.}~\bibnamefont {Osborn}},\
  }\bibfield  {title} {\bibinfo {title} {Two-loop background field calculations
  for arbitrary background fields},\ }\href
  {https://doi.org/10.1016/0550-3213(82)90212-7} {\bibfield  {journal}
  {\bibinfo  {journal} {Nucl. Phys. B}\ }\textbf {\bibinfo {volume} {207}},\
  \bibinfo {pages} {474} (\bibinfo {year} {1982})}\BibitemShut {NoStop}\bibitem [{\citenamefont {Bonanno}\ and\ \citenamefont
  {Zappala}(2001)}]{Bonanno:2000yp}\BibitemOpen
  \bibfield  {author} {\bibinfo {author} {\bibfnamefont {A.}~\bibnamefont
  {Bonanno}}\ and\ \bibinfo {author} {\bibfnamefont {D.}~\bibnamefont
  {Zappala}},\ }\bibfield  {title} {\bibinfo {title} {Towards an accurate
  determination of the critical exponents with the renormalization group flow
  equations},\ }\href {https://doi.org/10.1016/S0370-2693(01)00273-8}
  {\bibfield  {journal} {\bibinfo  {journal} {Phys. Lett. B}\ }\textbf
  {\bibinfo {volume} {504}},\ \bibinfo {pages} {181} (\bibinfo {year}
  {2001})},\ \Eprint {https://arxiv.org/abs/hep-th/0010095}
  {arXiv:hep-th/0010095} \BibitemShut {NoStop}\bibitem [{\citenamefont {Zappala}(2002)}]{Zappala:2002nx}\BibitemOpen
  \bibfield  {author} {\bibinfo {author} {\bibfnamefont {D.}~\bibnamefont
  {Zappala}},\ }\bibfield  {title} {\bibinfo {title} {Perturbative and
  nonperturbative aspects of the proper time renormalization group},\ }\href
  {https://doi.org/10.1103/PhysRevD.66.105020} {\bibfield  {journal} {\bibinfo
  {journal} {Phys. Rev. D}\ }\textbf {\bibinfo {volume} {66}},\ \bibinfo
  {pages} {105020} (\bibinfo {year} {2002})},\ \Eprint
  {https://arxiv.org/abs/hep-th/0202167} {arXiv:hep-th/0202167} \BibitemShut
  {NoStop}\bibitem [{\citenamefont {Litim}\ and\ \citenamefont
  {Pawlowski}(2002)}]{Litim:2002xm}\BibitemOpen
  \bibfield  {author} {\bibinfo {author} {\bibfnamefont {D.~F.}\ \bibnamefont
  {Litim}}\ and\ \bibinfo {author} {\bibfnamefont {J.~M.}\ \bibnamefont
  {Pawlowski}},\ }\bibfield  {title} {\bibinfo {title} {Completeness and
  consistency of renormalisation group flows},\ }\href
  {https://doi.org/10.1103/PhysRevD.66.025030} {\bibfield  {journal} {\bibinfo
  {journal} {Phys. Rev. D}\ }\textbf {\bibinfo {volume} {66}},\ \bibinfo
  {pages} {025030} (\bibinfo {year} {2002})},\ \Eprint
  {https://arxiv.org/abs/hep-th/0202188} {arXiv:hep-th/0202188} \BibitemShut
  {NoStop}\bibitem [{\citenamefont {Morris}(1998)}]{Morris:1998da}\BibitemOpen
  \bibfield  {author} {\bibinfo {author} {\bibfnamefont {T.~R.}\ \bibnamefont
  {Morris}},\ }\bibfield  {title} {\bibinfo {title} {Elements of the continuous
  renormalization group},\ }\href {https://doi.org/10.1143/PTPS.131.395}
  {\bibfield  {journal} {\bibinfo  {journal} {Prog. Theor. Phys. Suppl.}\
  }\textbf {\bibinfo {volume} {131}},\ \bibinfo {pages} {395} (\bibinfo {year}
  {1998})},\ \Eprint {https://arxiv.org/abs/hep-th/9802039}
  {arXiv:hep-th/9802039} \BibitemShut {NoStop}\bibitem [{\citenamefont {{Le Guillou}}\ and\ \citenamefont
  {Zinn-Justin}(1987)}]{LeGuillouZinnJustin1987}\BibitemOpen
  \bibfield  {author} {\bibinfo {author} {\bibfnamefont {J.~C.}\ \bibnamefont
  {{Le Guillou}}}\ and\ \bibinfo {author} {\bibfnamefont {J.}~\bibnamefont
  {Zinn-Justin}},\ }\bibfield  {title} {\bibinfo {title} {Accurate critical
  exponents for {Ising} like systems in non-integer dimensions},\ }\href
  {https://doi.org/10.1051/jphys:0198700480101900} {\bibfield  {journal}
  {\bibinfo  {journal} {J. Phys. (France)}\ }\textbf {\bibinfo {volume} {48}},\
  \bibinfo {pages} {19} (\bibinfo {year} {1987})}\BibitemShut {NoStop}\bibitem [{\citenamefont {El-Showk}\ \emph {et~al.}(2014)\citenamefont
  {El-Showk}, \citenamefont {Paulos}, \citenamefont {Poland}, \citenamefont
  {Rychkov}, \citenamefont {Simmons-Duffin},\ and\ \citenamefont
  {Vichi}}]{El-Showk:2013nia}\BibitemOpen
  \bibfield  {author} {\bibinfo {author} {\bibfnamefont {S.}~\bibnamefont
  {El-Showk}}, \bibinfo {author} {\bibfnamefont {M.}~\bibnamefont {Paulos}},
  \bibinfo {author} {\bibfnamefont {D.}~\bibnamefont {Poland}}, \bibinfo
  {author} {\bibfnamefont {S.}~\bibnamefont {Rychkov}}, \bibinfo {author}
  {\bibfnamefont {D.}~\bibnamefont {Simmons-Duffin}},\ and\ \bibinfo {author}
  {\bibfnamefont {A.}~\bibnamefont {Vichi}},\ }\bibfield  {title} {\bibinfo
  {title} {Conformal field theories in fractional dimensions},\ }\href
  {https://doi.org/10.1103/PhysRevLett.112.141601} {\bibfield  {journal}
  {\bibinfo  {journal} {Phys. Rev. Lett.}\ }\textbf {\bibinfo {volume} {112}},\
  \bibinfo {pages} {141601} (\bibinfo {year} {2014})},\ \Eprint
  {https://arxiv.org/abs/1309.5089} {arXiv:1309.5089} \BibitemShut {NoStop}\bibitem [{\citenamefont {Cappelli}\ \emph {et~al.}(2019)\citenamefont
  {Cappelli}, \citenamefont {Maffi},\ and\ \citenamefont
  {Okuda}}]{CappelliMaffiOkuda2019}\BibitemOpen
  \bibfield  {author} {\bibinfo {author} {\bibfnamefont {A.}~\bibnamefont
  {Cappelli}}, \bibinfo {author} {\bibfnamefont {L.}~\bibnamefont {Maffi}},\
  and\ \bibinfo {author} {\bibfnamefont {S.}~\bibnamefont {Okuda}},\ }\bibfield
   {title} {\bibinfo {title} {Critical {Ising} model in varying dimension by
  conformal bootstrap},\ }\href {https://doi.org/10.1007/JHEP01(2019)161}
  {\bibfield  {journal} {\bibinfo  {journal} {JHEP}\ }\textbf {\bibinfo
  {volume} {2019}}\bibfield  {number} {\bibinfo  {number} { (01)},\ \bibinfo
  {pages} {161}},\ }\Eprint {https://arxiv.org/abs/1811.07751}
  {arXiv:1811.07751 [hep-th]} \BibitemShut {NoStop}\bibitem [{\citenamefont {Kompaniets}\ and\ \citenamefont
  {Wiese}(2020)}]{KompanietsWiese2020}\BibitemOpen
  \bibfield  {author} {\bibinfo {author} {\bibfnamefont {M.~V.}\ \bibnamefont
  {Kompaniets}}\ and\ \bibinfo {author} {\bibfnamefont {K.~J.}\ \bibnamefont
  {Wiese}},\ }\bibfield  {title} {\bibinfo {title} {Fractal dimension of
  critical curves in the {$O(n)$}-symmetric $\phi^4$ model and crossover
  exponent at 6-loop order: Loop-erased random walks, self-avoiding walks,
  {Ising}, {XY}, and {Heisenberg} models},\ }\href
  {https://doi.org/10.1103/PhysRevE.101.012104} {\bibfield  {journal} {\bibinfo
   {journal} {Phys. Rev. E}\ }\textbf {\bibinfo {volume} {101}},\ \bibinfo
  {pages} {012104} (\bibinfo {year} {2020})},\ \Eprint
  {https://arxiv.org/abs/1908.07502} {arXiv:1908.07502 [cond-mat.stat-mech]}
  \BibitemShut {NoStop}\bibitem [{\citenamefont {Henriksson}\ \emph {et~al.}(2023)\citenamefont
  {Henriksson}, \citenamefont {Kousvos},\ and\ \citenamefont
  {Reehorst}}]{Henriksson:2022gpa}\BibitemOpen
  \bibfield  {author} {\bibinfo {author} {\bibfnamefont {J.}~\bibnamefont
  {Henriksson}}, \bibinfo {author} {\bibfnamefont {S.~R.}\ \bibnamefont
  {Kousvos}},\ and\ \bibinfo {author} {\bibfnamefont {M.}~\bibnamefont
  {Reehorst}},\ }\bibfield  {title} {\bibinfo {title} {Spectrum continuity and
  level repulsion: the {Ising} {CFT} from infinitesimal to finite
  $\varepsilon$},\ }\href {https://doi.org/10.1007/JHEP02(2023)218} {\bibfield
  {journal} {\bibinfo  {journal} {JHEP}\ }\textbf {\bibinfo {volume}
  {2023}}\bibfield  {number} {\bibinfo  {number} { (02)},\ \bibinfo {pages}
  {218}},\ }\Eprint {https://arxiv.org/abs/2207.10118} {arXiv:2207.10118}
  \BibitemShut {NoStop}\bibitem [{\citenamefont {Bonanno}\ \emph {et~al.}(2023)\citenamefont
  {Bonanno}, \citenamefont {Cappelli}, \citenamefont {Kompaniets},
  \citenamefont {Okuda},\ and\ \citenamefont {Wiese}}]{Bonanno:2022ztf}\BibitemOpen
  \bibfield  {author} {\bibinfo {author} {\bibfnamefont {C.}~\bibnamefont
  {Bonanno}}, \bibinfo {author} {\bibfnamefont {A.}~\bibnamefont {Cappelli}},
  \bibinfo {author} {\bibfnamefont {M.}~\bibnamefont {Kompaniets}}, \bibinfo
  {author} {\bibfnamefont {S.}~\bibnamefont {Okuda}},\ and\ \bibinfo {author}
  {\bibfnamefont {K.~J.}\ \bibnamefont {Wiese}},\ }\bibfield  {title} {\bibinfo
  {title} {Benchmarking the {Ising} universality class in $3 \le d < 4$
  dimensions},\ }\href {https://doi.org/10.21468/SciPostPhys.14.5.135}
  {\bibfield  {journal} {\bibinfo  {journal} {SciPost Phys.}\ }\textbf
  {\bibinfo {volume} {14}},\ \bibinfo {pages} {135} (\bibinfo {year} {2023})},\
  \Eprint {https://arxiv.org/abs/2210.03051} {arXiv:2210.03051} \BibitemShut
  {NoStop}\bibitem [{\citenamefont {Ballhausen}\ \emph {et~al.}(2004)\citenamefont
  {Ballhausen}, \citenamefont {Berges},\ and\ \citenamefont
  {Wetterich}}]{Ballhausen:2003gx}\BibitemOpen
  \bibfield  {author} {\bibinfo {author} {\bibfnamefont {H.}~\bibnamefont
  {Ballhausen}}, \bibinfo {author} {\bibfnamefont {J.}~\bibnamefont {Berges}},\
  and\ \bibinfo {author} {\bibfnamefont {C.}~\bibnamefont {Wetterich}},\
  }\bibfield  {title} {\bibinfo {title} {Critical phenomena in continuous
  dimension},\ }\href {https://doi.org/10.1016/j.physletb.2003.12.033}
  {\bibfield  {journal} {\bibinfo  {journal} {Phys. Lett. B}\ }\textbf
  {\bibinfo {volume} {582}},\ \bibinfo {pages} {144} (\bibinfo {year}
  {2004})},\ \Eprint {https://arxiv.org/abs/hep-th/0310213}
  {arXiv:hep-th/0310213} \BibitemShut {NoStop}\bibitem [{\citenamefont {Codello}\ \emph {et~al.}(2015)\citenamefont
  {Codello}, \citenamefont {Defenu},\ and\ \citenamefont
  {D'Odorico}}]{Codello:2014yfa}\BibitemOpen
  \bibfield  {author} {\bibinfo {author} {\bibfnamefont {A.}~\bibnamefont
  {Codello}}, \bibinfo {author} {\bibfnamefont {N.}~\bibnamefont {Defenu}},\
  and\ \bibinfo {author} {\bibfnamefont {G.}~\bibnamefont {D'Odorico}},\
  }\bibfield  {title} {\bibinfo {title} {Critical exponents of {O(N)} models in
  fractional dimensions},\ }\href {https://doi.org/10.1103/PhysRevD.91.105003}
  {\bibfield  {journal} {\bibinfo  {journal} {Phys. Rev. D}\ }\textbf {\bibinfo
  {volume} {91}},\ \bibinfo {pages} {105003} (\bibinfo {year} {2015})},\
  \Eprint {https://arxiv.org/abs/1410.3308} {arXiv:1410.3308} \BibitemShut
  {NoStop}\bibitem [{\citenamefont {Defenu}\ and\ \citenamefont
  {Codello}(2018)}]{Defenu:2017dec}\BibitemOpen
  \bibfield  {author} {\bibinfo {author} {\bibfnamefont {N.}~\bibnamefont
  {Defenu}}\ and\ \bibinfo {author} {\bibfnamefont {A.}~\bibnamefont
  {Codello}},\ }\bibfield  {title} {\bibinfo {title} {Scaling solutions in the
  derivative expansion},\ }\href {https://doi.org/10.1103/PhysRevD.98.016013}
  {\bibfield  {journal} {\bibinfo  {journal} {Phys. Rev. D}\ }\textbf {\bibinfo
  {volume} {98}},\ \bibinfo {pages} {016013} (\bibinfo {year} {2018})},\
  \Eprint {https://arxiv.org/abs/1711.01809} {arXiv:1711.01809} \BibitemShut
  {NoStop}\bibitem [{\citenamefont {Barvinsky}\ and\ \citenamefont
  {Vilkovisky}(1990)}]{Barvinsky:1990up}\BibitemOpen
  \bibfield  {author} {\bibinfo {author} {\bibfnamefont {A.~O.}\ \bibnamefont
  {Barvinsky}}\ and\ \bibinfo {author} {\bibfnamefont {G.~A.}\ \bibnamefont
  {Vilkovisky}},\ }\bibfield  {title} {\bibinfo {title} {Covariant perturbation
  theory. 2: Second order in the curvature. {G}eneral algorithms},\ }\href@noop
  {} {\bibfield  {journal} {\bibinfo  {journal} {Nucl. Phys. B}\ }\textbf
  {\bibinfo {volume} {333}},\ \bibinfo {pages} {471} (\bibinfo {year}
  {1990})}\BibitemShut {NoStop}\bibitem [{\citenamefont {Codello}\ and\ \citenamefont
  {Zanusso}(2013)}]{Codello:2012kq}\BibitemOpen
  \bibfield  {author} {\bibinfo {author} {\bibfnamefont {A.}~\bibnamefont
  {Codello}}\ and\ \bibinfo {author} {\bibfnamefont {O.}~\bibnamefont
  {Zanusso}},\ }\bibfield  {title} {\bibinfo {title} {On the non-local heat
  kernel expansion},\ }\href {https://doi.org/10.1063/1.4776234} {\bibfield
  {journal} {\bibinfo  {journal} {J. Math. Phys.}\ }\textbf {\bibinfo {volume}
  {54}},\ \bibinfo {pages} {013513} (\bibinfo {year} {2013})},\ \Eprint
  {https://arxiv.org/abs/1203.2034} {arXiv:1203.2034 [math-ph]} \BibitemShut
  {NoStop}\end{thebibliography}

\onecolumngrid
\appendix

\section*{End Matter}
\allowdisplaybreaks

\subsection*{\color{teal}Counter-term action}\vspace{-0.2cm}

The one-loop counter-term action is the sum over all critical dimensions of the poles of the one-loop effective action, $\Delta S_{1}=\sum_{d_{c}}\mu^{d-d_{c}}\Delta S_{1}(d_{c})$. Up to second order in derivatives, and summed over $d_c$, it reads \cite{FDR}
\begin{equation}
\Delta S_{1}=\frac{1}{(4\pi)^{\frac{d}{2}}}\int{\rm d}^{d}x\left\{ \frac{1}{2}(V'')^{\frac{d}{2}}\Gamma\big(-\tfrac{d}{2},0,X\big)-\frac{1}{12}(V'')^{\frac{d}{2}-3}(V^{(3)})^{2}\Gamma\big(3-\tfrac{d}{2},0,X\big)\frac{1}{2}(\partial\phi)^{2}+O(\partial^{4})\right\} ,\label{counter1summed}
\end{equation}
with $\Gamma(a,0,X)=\int_0^X{\rm d}t\,t^{a-1}e^{-t}$ and $X=V''/4\pi\mu^2$. This is an action of the same form as the bare one, with potential $\mathcal V$ and wave-function renormalization $\mathcal Z$ given by the two terms in braces; their running
\begin{equation}
-\mu\partial_{\mu}\mathcal{V}=\mu^{d}e^{-X}\,,\qquad
-\mu\partial_{\mu}\mathcal{Z}=-\tfrac{\mu^{d-6}}{6(4\pi)^{3}}(V^{(3)})^{2}e^{-X}\,,\label{mathVZ}
\end{equation}
reproduces the one-loop flow \eqref{oneloopVZ}.

At two loops the counter-terms of order $\partial^4$ and higher are also needed, since they enter the \dn{cbubble} with all powers of the momentum. To include them we reformulate \eqref{counter1summed} as a sharp proper-time cut-off,
\begin{equation}
\Delta S_{1}=\tfrac{1}{2}\int_{0}^{\tfrac{1}{4\pi\mu^2}}\frac{{\rm d}s}{s}\,{\rm Tr}\,e^{-sS^{(2)}}\,,\label{sharp}
\end{equation}
whose derivative expansion, by the heat-kernel expansion of ${\rm Tr}\,e^{-sS^{(2)}}$, reproduces \eqref{counter1summed} term by term: for instance, at constant field $\tfrac12\int_0^{1/4\pi\mu^2}\frac{{\rm d}s}{s}(4\pi s)^{-\frac d2}e^{-sV''}=\mathcal V$. Note that the cut-off acts on the counter-terms, not on the propagator, and that this reformulation is valid only for an action of the form $\int\{V+\frac12(\partial\phi)^2\}$, whose Hessian is a second-order operator; it does not extend beyond it. Only in the local potential approximation does the resulting one-loop flow coincide with a sharp proper-time RG \cite{Bonanno:2000yp,Zappala:2002nx,Litim:2002xm}.
Since $\mu$ enters only through the upper limit, $-\mu\partial_\mu1/4\pi\mu^2=2/4\pi\mu^2$, the one-loop beta functional is the heat-kernel trace at proper time $1/4\pi\mu^2$:
\begin{equation}
\beta_{1}=-\mu\partial_{\mu}\Delta S_{1}=\tfrac12\,4\pi\mu^2\,{\rm Tr}\,e^{-S^{(2)}/4\pi\mu^2}\,\frac{2}{4\pi\mu^2}={\rm Tr}\,e^{-S^{(2)}/4\pi\mu^{2}}\,,\label{beta1HK}
\end{equation}
which is \eqref{masterone} in closed form. At constant field the heat kernel gives $(4\pi s)^{-\frac d2}=\mu^d$ at $s=1/4\pi\mu^2$, and it gives $\beta_V^{(1)}=\mu^de^{-X}$; its $(\partial\phi)^2$ term gives $\beta_Z^{(1)}$, in agreement with \eqref{mathVZ}.

The two-loop diagrams need the Hessian of \eqref{sharp} at constant field to all orders in the momentum. From the non-local heat-kernel expansion \cite{Barvinsky:1990up,Codello:2012kq} one finds \cite{FDR2Lbis}
\begin{equation}
\begin{aligned}\Delta S_{1}^{(2)}(q^{2})&=\frac{1}{(4\pi)^{\frac d2}}\int_0^{\tfrac{1}{4\pi\mu^2}}\!{\rm d}s\,s^{-\frac d2}e^{-sV''}\Big[-\tfrac12V^{(4)}+\tfrac12(V^{(3)})^2\,s\!\int_0^1\!{\rm d}\xi\,e^{-s\xi(1-\xi)q^2}\Big]\\
&=-\tfrac12V^{(4)}\,\frac{(V'')^{\frac d2-1}}{(4\pi)^{\frac d2}}\,\Gamma\big(1-\tfrac d2,0,X\big)+\tfrac12(V^{(3)})^2\,\frac{1}{(4\pi)^{\frac d2}}\sum_{k\ge0}\frac{k!\,(-q^{2})^{k}}{(2k+1)!}\,(V'')^{\frac d2-2-k}\,\Gamma\big(2+k-\tfrac d2,0,X\big)\,,
\end{aligned}
\label{Hessian}
\end{equation}
where the series follows by expanding $e^{-s\xi(1-\xi)q^2}$ in powers of $q^2$, with $\int_0^1{\rm d}\xi\,\xi^k(1-\xi)^k=(k!)^2/(2k+1)!$ and $\int_0^{1/4\pi\mu^2}{\rm d}s\,s^{1+k-\frac d2}e^{-sV''}=(V'')^{\frac d2-2-k}\,\Gamma(2+k-\frac d2,0,X)$. The terms $k=0,1$ are $\mathcal{V}''$ and $\mathcal{Z}\,q^{2}$; the terms $k\ge2$ are the counter-terms $\propto (V^{(3)})^{2}\,\partial^{2k}$, with poles at $d_{c}\ge4+2k$. The Hessian of the one-loop beta functional \eqref{beta1HK} is
\begin{equation}
\beta_{1}^{(2)}(q^{2})=\mu^{d}e^{-X}\Big[-\frac{V^{(4)}}{4\pi\mu^2}+\frac{(V^{(3)})^{2}}{(4\pi\mu^2)^2}\int_{0}^{1}\!{\rm d}\xi\,e^{-\xi(1-\xi)q^{2}/4\pi\mu^2}\Big],\label{beta1Hess}
\end{equation}
whose $q^{2}$ term is again $\beta_{Z}^{(1)}=-\frac{\mu^{d-6}}{6(4\pi)^{3}}(V^{(3)})^{2}e^{-X}$.

The Hessian \eqref{Hessian} is the insertion in the \dn{cbubble} \eqref{cbubbledef}, which per unit volume is
\begin{equation}
\tfrac12\,\cbubblediag=\tfrac12\int_qG(q)\,\Delta S_{1}^{(2)}(q^2)\,,\qquad\qquad G(q)=\frac{1}{q^2+V''}\,.
\end{equation} In DR $\int_q q^{2k}G(q)=(-V'')^k\int_qG(q)$, with $\int_qG(q)=(4\pi)^{-\frac d2}\Gamma(1-\frac d2)(V'')^{\frac d2-1}$, so inside the loop we can set $q^2\to-V''$; the Schwinger exponent then combines as $e^{-sV''}e^{s\xi(1-\xi)V''}=e^{-sV''(1-\xi+\xi^2)}$. For the $(V^{(3)})^2$ part this gives
\begin{equation}
\begin{split}
\tfrac12\,\cbubblediag\,\Big|_{(V^{(3)})^2}&=\tfrac14(V^{(3)})^2\,\frac{\Gamma(1-\frac d2)(V'')^{\frac d2-1}}{(4\pi)^d}\int_0^1\!{\rm d}\xi\int_0^{\tfrac{1}{4\pi\mu^2}}\!{\rm d}s\,s^{1-\frac d2}e^{-sV''(1-\xi+\xi^2)}\\
&=\tfrac14(V^{(3)})^2\,\frac{(V'')^{d-3}}{(4\pi)^d}\,\Gamma(1-\tfrac d2)\,C(d,X)\,,
\end{split}
\end{equation}
where we expanded the exponential, $\int_0^{1/4\pi\mu^2}{\rm d}s\,s^{1-\frac d2+k}=(4\pi\mu^2)^{\frac d2-2-k}/(k+2-\frac d2)$, and used $X=V''/4\pi\mu^2$ and
\begin{equation}
J_k=\int_0^1\!{\rm d}\xi\,(1-\xi+\xi^2)^k=\sum_{j=0}^{k}(-1)^j\binom{k}{j}\frac{(j!)^2}{(2j+1)!}\,,
\end{equation}
which is \eqref{cbubble}. In the same way the $V^{(4)}$ part is
\begin{equation}
\tfrac12\,\cbubblediag\,\Big|_{V^{(4)}}=-\tfrac14V^{(4)}\,\frac{(V'')^{d-2}}{(4\pi)^d}\,\Gamma\big(1-\tfrac d2\big)\,X^{1-\frac d2}\sum_{k\ge0}\frac{(-X)^k}{k!\,(k+1-\frac d2)}\,,
\end{equation}
which is \eqref{cbubbleV4}.

Eqs.~\eqref{Hessian} and \eqref{beta1Hess} also provide what is needed for the closure of the flow. The kept counter-terms are the $k=0,1$ terms of the series in \eqref{Hessian}; the eliminated couplings are $S_\partial=-\hbar\,\Delta S_1|_\partial$, whose Hessian is minus the $k\ge2$ part of \eqref{Hessian},
\begin{equation}\label{Kpartial}
S_\partial^{(2)}(q^{2})=-\tfrac{(V^{(3)})^2}{2(4\pi)^{d/2}}\int_0^{1/4\pi\mu^2}\!{\rm d}s\,s^{1-\frac d2}e^{-sV''}\!\int_0^1\!{\rm d}\xi\,\big(e^{-s\xi(1-\xi)q^2}-1+s\xi(1-\xi)q^2\big)
\end{equation}
where the two subtracted terms are the kept counter-terms $\mathcal V''$ and $\mathcal Z q^2$. For example, since the Hessian of $W_a(\Box\phi)^2$ is $2W_aq^4$, the $k=2$ term of \eqref{Hessian} gives the complete value of $W_a$,
\begin{equation}
W_a=-\frac{(V^{(3)})^2}{240\,(4\pi)^{\frac d2}}\,(V'')^{\frac d2-4}\,\Gamma\big(4-\tfrac d2,0,X\big)=\frac{\mu^{d-8}}{d-8}\,\frac{(V^{(3)})^2}{120\,(4\pi)^4}+O(X)\,,
\end{equation}
whose leading term is \eqref{Wagauss}. Inserted in $\Delta\beta_{V\leftarrow W}$ of \eqref{DeltabetaVZW}, it modifies the threshold of the potential, in the units of the main text, by
\begin{equation}
\Delta\mathcal F^d_{W_a}(X)=\tfrac{1}{120}\,X^{\frac d2-2}e^{-X}\,\Gamma\big(4-\tfrac d2,0,X\big)=-\tfrac{1}{60(d-8)}X^2+\dots,
\end{equation}
the complete form of the correction in \eqref{calFexample}. Finally, the feedback of all the eliminated couplings on $\beta_V$ follows from \eqref{beta1Hess}. In the one-loop trace \eqref{beta1HK}, $S_\partial$ enters only through the Hessian, $S^{(2)}\to S^{(2)}+S_\partial^{(2)}(q^2)$, i.e.\ as a momentum-dependent shift of $V''$ inside the loop. Although $S_\partial$ is proportional to $(V^{(3)})^2$, it is a two-point insertion, exactly as the tadpole $\tfrac12V^{(4)}\delta\phi^2$: the response of the flow is therefore the coefficient of $V^{(4)}$ in \eqref{beta1Hess}, $-(\mu^d/4\pi\mu^2)\,e^{-X}=\partial\beta_V^{(1)}/\partial V''$. With $q^2\to-V''$ inside the loop this gives the feedback $\Delta\beta_V=-(\mu^d/4\pi\mu^2)\,e^{-X}S_\partial^{(2)}(-V'')$ used in the main text.

\subsection*{\color{teal}Closed forms for the threshold functions}\vspace{-0.2cm}

\begin{figure}[t]
\centering
\includegraphics[width=0.55\textwidth]{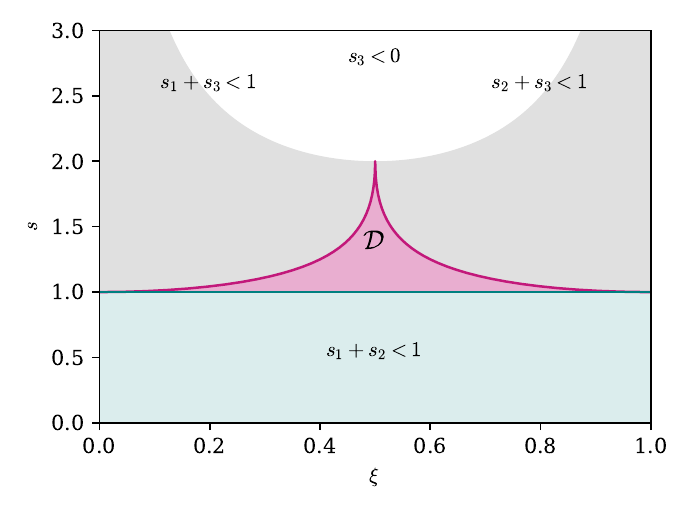}
\caption{The surface $\sigma_2=1$ in the variables $(\xi,s)$. The three counter-term regions $s_i+s_j<1$ are cancelled by the \dn{cbubble}; the two-loop thresholds are integrals over the compact domain $\mathcal D$, of area $\pi-3$. Above the grey region, $s_3<0$.}\label{fig:domainD}
\end{figure}

We work in units $4\pi\mu^2=1$. At one loop, summing the poles of all $d_c$ replaces $\int_0^\infty{\rm d}s$ by the cut-off $\int_0^{1/4\pi\mu^2}$, and $-\mu\partial_\mu$ evaluates the integrand at $s=1/4\pi\mu^2$, Eq.~\eqref{beta1HK}. At two loops the overall scale of the Schwinger parameters is $\sqrt{\sigma_2}$, with $\sigma_2\equiv s_1s_2+s_1s_3+s_2s_3$ homogeneous of degree two, and the same mechanism localizes the overall divergence on the surface $\sigma_2=(4\pi\mu^2)^{-2}=1$. The subdivergence regions are cancelled by the \dn{cbubble}: on the surface the three regions $s_i+s_j<1$ are disjoint, and in each of them the counter-term insertion cancels the \dn{sun} exactly \cite{FDR2Lbis}. What remains is the compact domain
\begin{equation}
\mathcal D=\{\sigma_2=1,\ s_i+s_j>1\ \text{for all pairs}\}\,.
\end{equation}
A convenient parametrization is $s=s_1+s_2$, $\xi=s_1/s$, so that $s_1=\xi s$, $s_2=(1-\xi)s$, $s_3=\frac1s-\xi(1-\xi) s$ and $s_1+s_2+s_3=(1-\xi+\xi^2) s+\frac1s$, with surface measure ${\rm d}\xi\,{\rm d}s$. In these variables $s_1+s_2>1$ is $s>1$, and the other two conditions give the upper bound (Fig.~\ref{fig:domainD}),
\begin{equation}\label{eq:EMD}
 \mathcal D=\Big\{0<\xi<1,\ 1<s<\frac{2}{1+\sqrt{1-4m^2}}\Big\},\qquad m=\min(\xi,1-\xi)\,,
\end{equation}
and the four thresholds are
\begin{align}
F(X)&=\frac13\int_{\mathcal D}\!{\rm d}\xi\,{\rm d}s\;e^{-X((1-\xi+\xi^2) s+\frac1s)}\,,\nonumber\\
F_{4^2}(X)&=-\frac23\int_{\mathcal D}\!{\rm d}\xi\,{\rm d}s\;\xi(1-\xi)\big(s-\xi(1-\xi) s^3\big)\,e^{-X((1-\xi+\xi^2) s+\frac1s)}\,,\nonumber\\
F_{3^24}(X)&=\frac29\int_{\mathcal D}\!{\rm d}\xi\,{\rm d}s\;\Big[2\xi(1-\xi)\big((1-\xi+\xi^2) s+\tfrac1s\big)\big(s-\xi(1-\xi) s^3\big)\nonumber\\
&\hspace{1.6cm}+(1-2\xi(1-\xi))s^2+\big(\tfrac1s-\xi(1-\xi) s\big)^2\Big]e^{-X((1-\xi+\xi^2) s+\frac1s)}\,,\nonumber\\
F_{3^4}(X)&=\frac1{18}\int_{\mathcal D}\!{\rm d}\xi\,{\rm d}s\;\Big[(1-3\xi(1-\xi))s^3+\big(\tfrac1s-\xi(1-\xi) s\big)^3\nonumber\\
&\hspace{1.6cm}-2\big((1-\xi+\xi^2) s+\tfrac1s\big)\Big((1-2\xi(1-\xi))s^2+\big(\tfrac1s-\xi(1-\xi) s\big)^2\Big)\nonumber\\
&\hspace{3.2cm}-\xi(1-\xi)\big((1-\xi+\xi^2) s+\tfrac1s\big)^2\big(s-\xi(1-\xi) s^3\big)\Big]e^{-X((1-\xi+\xi^2) s+\frac1s)}\,.\label{eq:EMsurface}
\end{align}
They are manifestly entire in $X$ and hold for $X<0$ as well. The area of $\mathcal D$ is $\pi-3$, so $F(0)=\frac\pi3-1$.

For $X>0$ the same functions can be written as the genuine two-loop diagram, an integral over the whole surface $\sigma_2=1$ mapped to the simplex $\Delta=\{\theta_i\ge0,\ \theta_1+\theta_2+\theta_3=1\}$ by $s_i=\theta_i/\sqrt{\sigma_2}$, minus the counter-term insertions, i.e.\ the regions $s=s_1+s_2<1$:
\begin{align}
F(X)&=\frac16A(X)-\int_0^1\!{\rm d}\xi\int_0^1\!{\rm d}s\,e^{-X((1-\xi+\xi^2)s+\frac1s)}\,,\nonumber\\
F_{4^2}(X)&=-\frac13A_{4^2}(X)+2\int_0^1\!{\rm d}\xi\int_0^1\!{\rm d}s\,\xi(1-\xi)\big(s-\xi(1-\xi)s^3\big)\,e^{-X((1-\xi+\xi^2)s+\frac1s)}\,,\nonumber\\
F_{3^24}(X)&=\frac19A_{3^24}(X)-\frac23\int_0^1\!{\rm d}\xi\int_0^1\!{\rm d}s\,\Big[2\xi(1-\xi)\big((1-\xi+\xi^2)s+\tfrac1s\big)\big(s-\xi(1-\xi)s^3\big)\nonumber\\
&\hspace{2.6cm}+(1-2\xi(1-\xi))s^2+\big(\tfrac1s-\xi(1-\xi)s\big)^2\Big]e^{-X((1-\xi+\xi^2)s+\frac1s)}\,,\nonumber\\
F_{3^4}(X)&=\frac1{36}A_{3^4}(X)-\frac16\int_0^1\!{\rm d}\xi\int_0^1\!{\rm d}s\,\Big[(1-3\xi(1-\xi))s^3+\big(\tfrac1s-\xi(1-\xi)s\big)^3\nonumber\\
&\hspace{2.6cm}-2\big((1-\xi+\xi^2)s+\tfrac1s\big)\Big((1-2\xi(1-\xi))s^2+\big(\tfrac1s-\xi(1-\xi)s\big)^2\Big)\nonumber\\
&\hspace{3.6cm}-\xi(1-\xi)\big((1-\xi+\xi^2)s+\tfrac1s\big)^2\big(s-\xi(1-\xi)s^3\big)\Big]e^{-X((1-\xi+\xi^2)s+\frac1s)}\,,\label{eq:EMb0b44}
\end{align}
where, with $\sigma_2=\theta_1\theta_2+\theta_1\theta_3+\theta_2\theta_3$ and $\sigma_3=\theta_1\theta_2\theta_3$ now functions on $\Delta$,
\begin{equation}\label{eq:EMA}
\begin{gathered}
A(X)=\int_\Delta\frac{e^{-X/\sqrt{\sigma_2}}}{\sigma_2^{3/2}}\,,\qquad\qquad
A_{4^2}(X)=\int_\Delta\frac{\sigma_3\,e^{-X/\sqrt{\sigma_2}}}{\sigma_2^{3}}\,,\\[8pt]
A_{3^24}(X)=\int_\Delta\frac{\big[2\sigma_3+\sigma_2(1-2\sigma_2)\big]e^{-X/\sqrt{\sigma_2}}}{\sigma_2^{7/2}}\,,\qquad\qquad
A_{3^4}(X)=\int_\Delta\frac{\big[\sigma_2(\sigma_2-1)+\sigma_3(3\sigma_2-1)\big]e^{-X/\sqrt{\sigma_2}}}{\sigma_2^{4}}\,.
\end{gathered}
\end{equation}
The first one reduces to a single integral,
\begin{equation}\label{eq:EMA1d}
 A(X)=\frac4X\Big\{\frac{\pi}{\sqrt3}e^{-\sqrt3X}-3\int_0^\infty\!{\rm d}\xi\,\frac{\cosh\xi\,e^{-2X\cosh\xi}}{\cosh3\xi}\Big\}\,.
\end{equation}
Expanding the exponential under the integrals \eqref{eq:EMsurface} gives Taylor coefficients of the form $r_1+r_2\pi$, with $r_{1,2}$ rational, which are the series \eqref{F} and \eqref{Fz} of the main text.

The closed thresholds \eqref{calF} and \eqref{Bdseries} of the $(V,Z)$ closure have closed forms of the same kind. The eliminated couplings enter through the counter-term loop, on the slice $s_1+s_2=\sigma<1$, $s_3=1-\xi(1-\xi)\sigma$, where $\sigma_2=\sigma$ and $s_1+s_2+s_3=1+(1-\xi+\xi^2)\sigma$; the weight $\sigma^{1-\frac d2}$ carries the canonical dimension of the eliminated couplings. One finds
\begin{align}
\mathcal F^d(X)&=F(X)+\tfrac12e^{-X}\!\int_0^1\!{\rm d}\sigma\,\sigma^{1-\frac d2}\Big\{\int_0^1\!{\rm d}\xi\,e^{-X(1-\xi+\xi^2)\sigma}-\big(1+\tfrac{X\sigma}6\big)\,e^{-X\sigma}\Big\}\,,\nonumber\\
\mathcal F^d_{4^2}(X)&=F_{4^2}(X)+e^{-X}\!\int_0^1\!{\rm d}\sigma\,\sigma^{1-\frac d2}\Big\{-\int_0^1\!{\rm d}\xi\,e^{-X(1-\xi+\xi^2)\sigma}\,\xi(1-\xi)\sigma\big(1-\xi(1-\xi)\sigma\big)+\tfrac\sigma6\,e^{-X\sigma}\Big\}\,,\nonumber\\
\mathcal F^d_{3^24}(X)&=F_{3^24}(X)+e^{-X}\!\int_0^1\!{\rm d}\sigma\,\sigma^{1-\frac d2}\Big\{\int_0^1\!{\rm d}\xi\,e^{-X(1-\xi+\xi^2)\sigma}\Big(\tfrac23\big(1+(1-\xi+\xi^2)\sigma\big)\xi(1-\xi)\sigma\big(1-\xi(1-\xi)\sigma\big)\nonumber\\
&\hphantom{{}=F_{3^24}(X)+e^{-X}\!\int_0^1\!{\rm d}\sigma\,\sigma^{1-\frac d2}\Big\{}+\tfrac13\big[(1-2\xi(1-\xi))\sigma^2+\big(1-\xi(1-\xi)\sigma\big)^2\big]\Big)-\tfrac{6+X\sigma+6\sigma^2}{18}\,e^{-X\sigma}\Big\}\,,\nonumber\\
\mathcal F^d_{3^4}(X)&=F_{3^4}(X)+e^{-X}\!\int_0^1\!{\rm d}\sigma\,\sigma^{1-\frac d2}\Big\{\int_0^1\!{\rm d}\xi\,e^{-X(1-\xi+\xi^2)\sigma}\Big(\tfrac1{12}\big[(1-3\xi(1-\xi))\sigma^3+\big(1-\xi(1-\xi)\sigma\big)^3\big]\nonumber\\
&\hphantom{{}=F_{3^4}(X)+e^{-X}\!\int_0^1\!{\rm d}\sigma\,\sigma^{1-\frac d2}\Big\{}-\tfrac16\big(1+(1-\xi+\xi^2)\sigma\big)\big[(1-2\xi(1-\xi))\sigma^2+\big(1-\xi(1-\xi)\sigma\big)^2\big]\nonumber\\
&\hphantom{{}=F_{3^4}(X)+e^{-X}\!\int_0^1\!{\rm d}\sigma\,\sigma^{1-\frac d2}\Big\{}-\tfrac1{12}\big(1+(1-\xi+\xi^2)\sigma\big)^2\xi(1-\xi)\sigma\big(1-\xi(1-\xi)\sigma\big)\Big)\nonumber\\
&\hphantom{{}=F_{3^4}(X)+e^{-X}\!\int_0^1\!{\rm d}\sigma\,\sigma^{1-\frac d2}\Big\{}+\tfrac{6+(X+10)\sigma+(2X+6)\sigma^2+6\sigma^3}{72}\,e^{-X\sigma}\Big\}\,.\label{eq:EMclosed}
\end{align}
The first is equivalent to \eqref{calF}. The terms with $e^{-X\sigma}$ are the subtractions of the kept counter-terms $\mathcal V$ and $\mathcal Z$: they cancel the $\xi$ integrals through order $\sigma$, so the integrals converge for $d<8$. Expanding in $X$, every moment gives $\int_0^1{\rm d}\sigma\,\sigma^{1-\frac d2+k}=\frac{2}{2k+4-d}$, so $\mathcal F^d-F$ and $\mathcal F^d_i-F_i$ are sums of simple poles at $d=8,10,\dots$ with rational residues:
\begin{equation}\label{eq:EMRseries}
\begin{aligned}
\mathcal F^d-F&=-\tfrac{1}{60(d-8)}X^2+\big(\tfrac1{60(d-8)}+\tfrac{13}{840(d-10)}\big)X^3+\dots,\\
\mathcal F^d_{4^2}-F_{4^2}&=-\tfrac{1}{15(d-8)}+\big(\tfrac{2}{15(d-8)}+\tfrac{11}{210(d-10)}\big)X-\big(\tfrac{1}{10(d-8)}+\tfrac{47}{420(d-10)}+\tfrac{13}{630(d-12)}\big)X^2+\dots,\\
\mathcal F^d_{3^24}-F_{3^24}&=\tfrac{1}{15(d-8)}+\tfrac{11}{315(d-10)}-\big(\tfrac{1}{15(d-8)}+\tfrac{25}{126(d-10)}+\tfrac{26}{945(d-12)}\big)X\\
&\quad+\big(\tfrac{1}{45(d-8)}+\tfrac{19}{105(d-10)}+\tfrac{4}{27(d-12)}+\tfrac{113}{10395(d-14)}\big)X^2+\dots,\\
\mathcal F^d_{3^4}-F_{3^4}&=-\tfrac{53}{1260(d-10)}-\tfrac{13}{3780(d-12)}+\big(-\tfrac{1}{90(d-8)}+\tfrac{9}{140(d-10)}+\tfrac{41}{630(d-12)}+\tfrac{113}{41580(d-14)}\big)X\\
&\quad+\big(\tfrac{1}{72(d-8)}-\tfrac{1}{36(d-10)}-\tfrac{79}{945(d-12)}-\tfrac{41}{990(d-14)}-\tfrac{2329}{2162160(d-16)}\big)X^2+\dots,
\end{aligned}
\end{equation}
which, added to \eqref{F} and \eqref{Fz}, give the series \eqref{Bdseries} of the main text.

\end{document}